\documentclass{article} 
\usepackage{iclr2027_conference,times}

\iclrfinalcopy          

\usepackage{amsmath,amsfonts,bm}

\def\eqref#1{equation~\ref{#1}}

\def\1{\bm{1}}

\DeclareMathAlphabet{\mathsfit}{\encodingdefault}{\sfdefault}{m}{sl}
\SetMathAlphabet{\mathsfit}{bold}{\encodingdefault}{\sfdefault}{bx}{n}

\usepackage{hyperref}
\usepackage{url}
\usepackage{booktabs}
\usepackage{multirow}
\usepackage{graphicx}
\usepackage{array}
\usepackage{booktabs}
\usepackage{makecell}
\usepackage{amssymb}
\usepackage{graphicx}
\usepackage[table]{xcolor}

\usepackage[most]{tcolorbox}

\usepackage{seqsplit}

\usepackage{tabularx}
\usepackage{array}
\usepackage{booktabs}
\usepackage{makecell}

\usepackage{makecell}
\usepackage{pifont}
\usepackage[table]{xcolor}

\usepackage[most]{tcolorbox}
\usepackage{listings}

\usepackage{amsthm}

\newtcblisting{promptbox}[1]{
    enhanced,
    breakable,
    colback=gray!3,
    colframe=gray!60,
    boxrule=0.6pt,
    arc=2pt,
    title={#1},
    fonttitle=\bfseries,
    listing only,
    listing engine=listings,
    listing options={
        basicstyle=\ttfamily\footnotesize,
        breaklines=true,
        breakatwhitespace=false,
        columns=fullflexible,
        keepspaces=true,
        showstringspaces=false,
        upquote=true,
        aboveskip=0pt,
        belowskip=0pt
    },
    left=6pt,
    right=6pt,
    top=5pt,
    bottom=5pt
}

\title{
\makebox[0pt][r]{%
    \raisebox{-0.6\height}[0pt][0pt]{%
        \includegraphics[height=1.9cm]{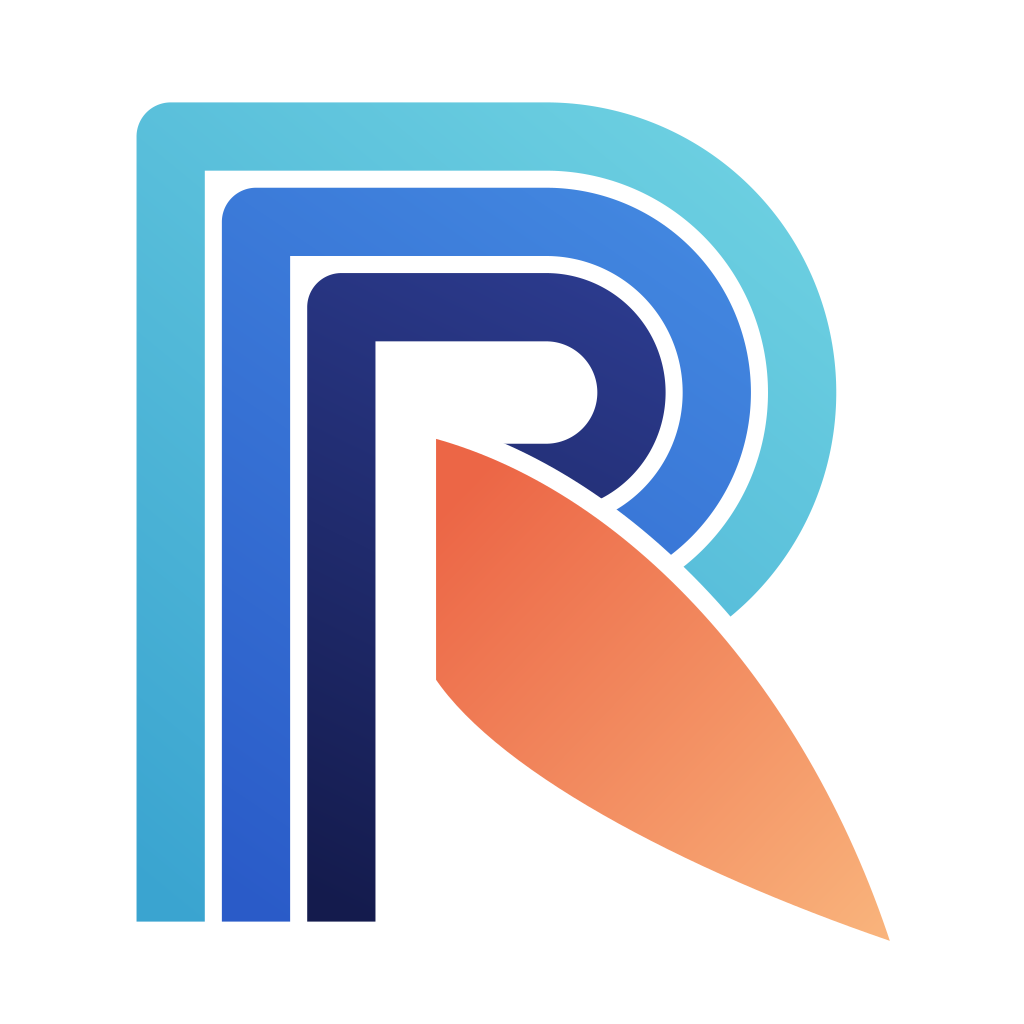}
    }\hspace{0.6cm}%
}%
Agent-R: Making More Evidence Matter in Agentic Multi-Path Recommendation}

\author{%
  \textbf{Wei Yang$^{1}$\thanks{Equal contribution.}, Zihan Lin$^{1}$\footnotemark[1], Zhishan Jiang$^{1}$,
  Yiqun Chen$^{2}$, Yu Xia$^{1}$, Rui Zhong$^{1}$,} \\
  \textbf{Jiaxin Mao$^{2}$,
  Cheng Chen$^{1}$, Huan Ren$^{1}$} \\
  $^{1}$Xiaohongshu Inc. \\
  $^{2}$Renmin University of China
}

\begin{document}

\maketitle
\lhead{Preprint}

\begin{abstract}
Modern recommender systems leverage heterogeneous recommendation pathways to capture different aspects of user preferences, while large language models (LLMs) offer new opportunities for contextual understanding and personalized decision-making.
However, \textbf{richer recommendation evidence does not necessarily translate into better recommendations}: relevant items may be overlooked during candidate selection, while retrieved items may remain under-ranked due to insufficient contextual preference modeling.
This raises a central challenge for \textbf{agentic multi-path recommendation}: how to effectively coordinate heterogeneous recommendation evidence and translate it into personalized decisions.
To address this challenge, we propose \textbf{Agent-R}, a multi-agent recommendation framework that connects two complementary processes: \textbf{candidate consideration} and \textbf{contextual preference refinement}.
Specifically, a Planning Agent coordinates heterogeneous recommendation pathways to adapt candidate selection under a fixed budget, while a Ranking Agent leverages user memory, contextual information, and existing recommendation signals to refine personalized rankings.
Extensive experiments across diverse recommendation domains demonstrate that Agent-R improves candidate coverage and ranking quality, achieving an average relative improvement of 17.8\% in Recall@10 over the strongest multi-route fusion baselines.
Further analyses reveal how candidate adaptation and contextual ranking contribute to final recommendations by discovering relevant items and refining personalized preferences.
Code is available at \url{https://github.com/llm-ml/Agent-R.git}.
\end{abstract}

\section{Introduction}
\label{sec:intro}

Modern recommender systems increasingly rely on multiple
specialized models to capture different aspects of user
preferences, including collaborative patterns, generative
representations, semantic relevance, and historical
interactions~\cite{covington2016deep,liu2022neural,zhu2024collaborative}.
Rather than producing a single unified view of user interests,
these models provide heterogeneous recommendation evidence,
often identifying complementary candidates through distinct
signals and inductive biases.
Meanwhile, recent advances in large language models (LLMs)
have enabled increasingly capable recommendation agents
that leverage semantic knowledge, user histories, and
contextual information to support personalized
decisions~\cite{wang2023recagent,zhang2024generative,huang2025recommender,geng2022recommendation,bao2023tallrec}.
However, integrating LLM agents into such systems raises
an important question: \emph{how can the rich evidence
already produced by specialized recommenders be effectively
translated into personalized recommendation decisions?}
The opportunity lies not simply in replacing existing
recommendation models with LLMs, but in enabling LLM agents
to work with the evidence these models already provide.

Recent studies have explored different ways to integrate
LLMs into recommendation pipelines, including LLM-based
reranking, personalized multi-channel routing, parallel
retrieval, and contextual memory
augmentation~\cite{zheng2026routepo,han2025rethinking,li2026rrcm,huang2025unleashing}.
While these advances demonstrate the value of LLMs at
different recommendation stages, they also expose a
persistent challenge: \textbf{access to richer recommendation
evidence does not necessarily translate into better
final recommendations}.
Under a limited candidate budget, relevant items identified
by complementary recommendation pathways may be excluded
before ranking.
Conversely, even successfully retrieved items may remain
under-ranked when their relevance depends on contextual
preferences not fully reflected by existing recommendation
scores.
Improving candidate retrieval alone cannot ensure that
relevant items are prioritized, while stronger reranking
cannot recover candidates omitted upstream.
The central challenge is therefore not simply to improve
retrieval or ranking in isolation, but to determine how
heterogeneous recommendation evidence can be effectively
incorporated into both stages of personalized decision-making.

This motivates a decision-centric perspective on
\textbf{agentic multi-path recommendation}.
We distinguish two complementary forms of intervention
through which recommendation evidence can contribute to
final decisions.
The first concerns \emph{candidate consideration}:
determining which items from heterogeneous recommendation
pathways should occupy a limited candidate slate.
The second concerns \emph{preference refinement}:
determining how the selected items should be prioritized
according to user context and existing recommendation
signals~\cite{covington2016deep,huang2025comprehensive}.
These decisions address distinct limitations.
Candidate adaptation expands what the system can recommend,
whereas contextual preference refinement improves how
available candidates are ranked.
Importantly, the benefits of these interventions need
not coincide: newly retrieved candidates may remain
under-ranked, while contextual refinement can also
improve decisions over previously available items.
This leads to our central research question:
\emph{How can LLM agents coordinate heterogeneous
recommendation evidence and refine contextual preferences
to turn candidate opportunities into personalized
recommendation decisions?}

To address this challenge, we propose \textbf{Agent-R},
an agentic multi-path recommendation framework that
connects heterogeneous recommendation evidence with
contextual preference decisions through two complementary
processes.
For \textbf{candidate consideration}, Agent-R introduces
an LLM-based Planning Agent that coordinates multiple
recommendation pathways, including collaborative,
generative, semantic, and memory-based retrieval.
Rather than directly generating recommendations,
the Planning Agent produces user-specific adjustments
to heterogeneous evidence, which are executed through
a deterministic candidate adaptation mechanism under
a fixed retrieval budget.
For \textbf{preference refinement}, Agent-R employs
a Ranking Agent that leverages structured user memory,
item information, and multi-path recommendation evidence
to learn contextual preference residuals over an explicit
ranking prior.
This allows the model to refine personalized preferences
while retaining access to the recommendation signals
captured by specialized models.
Together, these two processes enable Agent-R to expand the set of relevant candidates available
for consideration and improve how those candidates
are prioritized, turning heterogeneous recommendation
evidence into more effective personalized decisions.

Our main contributions are summarized as follows:
\begin{itemize}
    \item A \textbf{decision-centric perspective on agentic multi-path recommendation} is introduced, emphasizing two complementary decisions: candidate consideration and contextual preference refinement.

    \item We propose \textbf{Agent-R}, a multi-agent recommendation framework that combines \textbf{agentic evidence coordination} for adaptive candidate selection with \textbf{contextual preference refinement} for personalized ranking, connecting heterogeneous recommendation pathways with user-specific context.

    \item \textbf{Extensive experiments and analyses} demonstrate improvements in candidate coverage and ranking quality, revealing how newly discovered and existing candidates contribute to final recommendations.
\end{itemize}

\section{Related Work}
\label{sec:related_work}

Recent advances in large language models (LLMs) have motivated extensive research on LLM-enhanced and agentic recommendation.
Early studies explore LLMs as recommendation models through language generation and instruction tuning, including P5~\cite{geng2022recommendation}, OpenP5~\cite{xu2024openp5}, TALLRec~\cite{bao2023tallrec}, and LLM4Rec~\cite{zhu2024collaborative}, while subsequent approaches enhance conventional recommenders through semantic augmentation and representation alignment~\cite{wei2024llmrec,ren2024representation}.
More recent agentic frameworks, such as RecAgent~\cite{wang2023recagent}, InteRecAgent~\cite{huang2025recommender}, Agent4Rec~\cite{zhang2024generative}, AgentCF~\cite{zhang2024agentcf}, and MACRec~\cite{wang2024macrec}, introduce planning, memory, and multi-agent collaboration into recommendation.
Retrieval-augmented approaches further connect LLM reasoning with collaborative knowledge and specialized retrieval agents~\cite{zhu2025collaborative,maragheh2025arag}.
These studies highlight the potential of LLMs for enriching recommendation processes, motivating closer integration between agent reasoning and existing recommendation evidence.

A complementary line of work investigates how to combine heterogeneous recommendation pathways and ranking experts.
Traditional methods, including CombMNZ~\cite{fox1994combination}, Reciprocal Rank Fusion~\cite{cormack2009reciprocal}, and LambdaMART~\cite{burges2010ranknet,wu2010adapting}, aggregate recommendation signals through fixed or learned fusion functions.
Recent multi-channel approaches further investigate adaptive retrieval and fusion strategies~\cite{covington2016deep,huang2025comprehensive,zhang2025optimizing,huang2025unleashing}.
LLM-based methods extend this direction: QuEREC~\cite{han2025rethinking} integrates semantic and collaborative retrieval, RoutePO~\cite{zheng2026routepo} learns personalized routing policies, and RRCM~\cite{li2026rrcm} incorporates ranking feedback into memory retrieval.
Building on these advances, Agent-R focuses on translating heterogeneous recommendation evidence into personalized decisions, coordinating specialized pathways for budgeted candidate consideration and subsequently refining candidate priorities through contextual preferences and inherited ranking evidence.

\section{Problem Formulation}
\label{sec:problem_formulation}

We consider personalized recommendation over a user set
$\mathcal{U}$ and an item catalog $\mathcal{I}$.
For each user $u \in \mathcal{U}$, let $H_u$ denote the
observed interaction history, and let $x_i$ represent
the available attributes of item $i \in \mathcal{I}$.
We assume access to $M$ specialized recommendation
pathways, each producing a ranked candidate list
$R_u^{(m)}$ based on its underlying recommendation signals.
Together, these pathways form a heterogeneous recommendation
source $\mathcal{R}_u = \{R_u^{(m)}\}_{m=1}^{M}$,
with an accessible candidate universe
$\mathcal{P}_u = \bigcup_{m=1}^{M} R_u^{(m)}$.
Different pathways may identify overlapping or complementary
candidates, providing distinct evidence about potential
user--item relevance.

We formulate recommendation as two connected decisions: \emph{candidate consideration}, which selects a budgeted slate $\mathcal{C}_u\subseteq\mathcal{P}_u$ of size $K$, and \emph{preference refinement}, which determines its personalized ordering $\pi_u\in\operatorname{Perm}(\mathcal{C}_u)$:
\begin{equation}
\begin{aligned}
\mathcal{C}_u
&= f_{\mathrm{con}}(H_u,\mathcal{R}_u,\mathcal{X};K),\\
\pi_u
&= f_{\mathrm{pref}}(H_u,\mathcal{C}_u,\mathcal{E}_u,\mathcal{X}),
\end{aligned}
\label{eq:recommendation_decisions}
\end{equation}
where $\mathcal{X}=\{x_i\}_{i\in\mathcal{I}}$ denotes item attributes and $\mathcal{E}_u$ represents candidate-level recommendation evidence.
The overall objective is to maximize expected top-$k$ recommendation utility:
\begin{equation}
\begin{aligned}
\max_{\mathcal{C}_u,\pi_u}
\quad &
\mathbb{E}_{Y_u\mid H_u,\mathcal{R}_u}
\left[\mathcal{Q}_k(\pi_u,Y_u)\right],\\
\text{s.t.}\quad
&|\mathcal{C}_u|=K,\quad
\pi_u\in\operatorname{Perm}(\mathcal{C}_u),
\end{aligned}
\label{eq:recommendation_objective}
\end{equation}
where $Y_u$ denotes the relevant item set and $\mathcal{Q}_k$ measures ranking quality, such as Recall@k or NDCG@k, with $k\leq K$.

Crucially, these decisions address distinct sources of recommendation failure. For any user with $Y_u\neq\emptyset$, Recall@k admits the exact decomposition
\begin{equation}
\underbrace{
\frac{|Y_u\cap\pi_u^{:k}|}{|Y_u|}
}_{\mathrm{Recall@}k}
=
\underbrace{
\frac{|Y_u\cap\mathcal{C}_u|}{|Y_u|}
}_{\text{Candidate Availability}}
\cdot
\underbrace{
\frac{|Y_u\cap\pi_u^{:k}|}
{|Y_u\cap\mathcal{C}_u|}
}_{\text{Ranking Utilization}},
\label{eq:discovery_decision_decomposition}
\end{equation}
where $\pi_u^{:k}$ denotes the top-$k$ items and the second factor is defined as zero when no relevant candidate is retrieved.
Candidate consideration determines which relevant items are available, while preference refinement determines how effectively they are prioritized.
This distinction motivates Agent-R's two complementary mechanisms: \emph{agentic evidence coordination} for candidate consideration and \emph{contextual preference refinement} for personalized ranking.

\begin{figure*}[t]
    \centering
    \includegraphics[width=\textwidth]{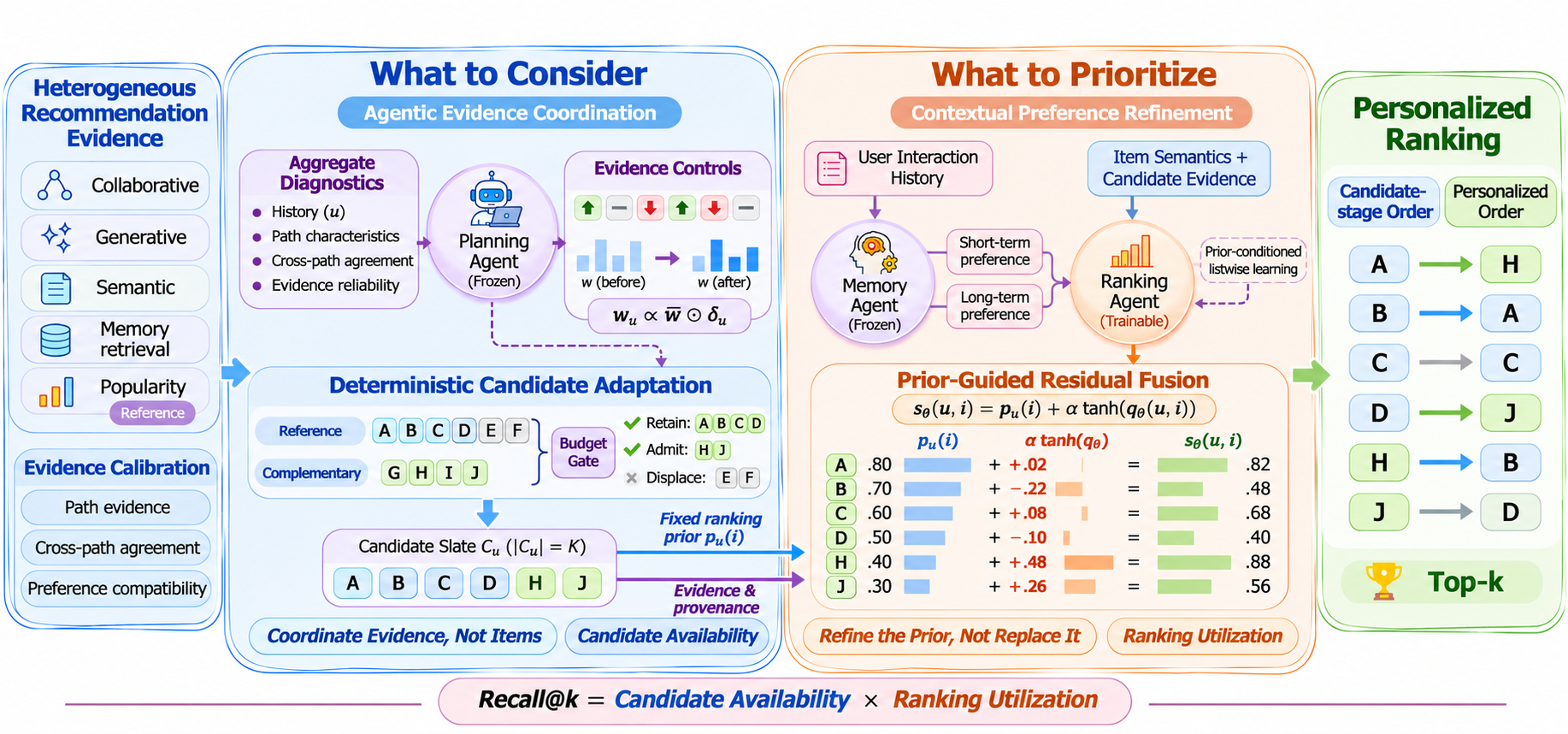}
    \caption{
    \textbf{Overview of Agent-R.}
    Agent-R transforms heterogeneous evidence from multiple recommendation pathways into personalized recommendations through two complementary decision processes.
    In \emph{Candidate Consideration}, a Planning Agent coordinates multi-path evidence to guide the construction of an adapted candidate slate.
    In \emph{Contextual Preference Refinement}, a Memory Agent captures short- and long-term user preferences, while a trainable Ranking Agent integrates personalized context with recommendation evidence to refine candidate priorities.
    Together, these processes determine \emph{what to consider} and \emph{what to prioritize} for personalized recommendation.
    }
    \label{fig:agent_r_overview}
\end{figure*}

\section{Method}
\label{sec:method}

We propose \textbf{Agent-R}, an agentic multi-path recommendation framework that transforms heterogeneous recommendation evidence into personalized decisions through two complementary mechanisms.
As illustrated in Fig.~\ref{fig:agent_r_overview}, \emph{agentic evidence coordination} integrates signals from specialized recommendation pathways, where a Planning Agent guides a deterministic Candidate Executor to construct a fixed-budget candidate slate.
Subsequently, \emph{contextual preference refinement} leverages a Memory Agent to capture user preferences and a trainable Ranking Agent to refine candidate priorities using contextual relevance and the inherited ranking prior.
Together, these mechanisms connect heterogeneous recommendation evidence with personalized candidate selection and ranking, without modifying the underlying recommendation models.

\subsection{Heterogeneous Recommendation Evidence}
\label{sec:heterogeneous_evidence}

\paragraph{Multi-Path Evidence Representation.}
Agent-R integrates heterogeneous recommendation pathways that capture collaborative, semantic, and historical preference signals.
Since their prediction scores are not directly comparable, we construct a shared evidence representation primarily from within-path rankings rather than raw model scores.
Specifically, we select a reference pathway based on validation performance and use the remaining pathways to construct a complementary candidate pool.
For each candidate $i$, we organize its recommendation evidence into three components:
\begin{equation}
\mathbf{e}_u(i)
=
\left[
\underbrace{\mathbf{e}^{\mathrm{route}}_u(i)}_{\text{Path-specific}},
\underbrace{e^{\mathrm{agr}}_u(i)}_{\text{Cross-path agreement}},
\underbrace{\mathbf{e}^{\mathrm{pref}}_u(i)}_{\text{Preference compatibility}}
\right].
\label{eq:heterogeneous_evidence}
\end{equation}
The first component captures pathway-specific ranking support, including the reference ranking; the second measures agreement across retrieval pathways; and the third reflects compatibility with the user's observed interaction history.
These signals preserve complementary recommendation evidence without modifying the underlying recommenders.
Notably, preference compatibility is derived from historical interactions and item attributes, independently of the LLM-generated memory used in subsequent contextual ranking.

\paragraph{Evidence Calibration and Coordination Interface.}
To make heterogeneous evidence channels comparable, we apply validation-based isotonic calibration to align individual signals with observed recommendation relevance.
The resulting calibrated evidence $\widetilde{\mathbf{e}}_u(i)$ provides a common representation for candidate evaluation, while preserving the distinct contributions of different pathways.
We further establish a global evidence-weight reference $\bar{\mathbf{w}}$ from validation performance, which serves as the starting point for user-conditioned adjustments.

This representation supports two complementary interfaces: candidate-level evidence for deterministic selection and aggregated retrieval diagnostics for the Planning Agent.
The latter coordinates the relative importance of evidence channels without directly manipulating individual candidates.
Detailed evidence construction and calibration procedures are provided in Appendix~\ref{sec:appendix_evidence}.

\subsection{Agentic Evidence Coordination}
\label{sec:agentic_evidence_coordination}

\paragraph{Retrieval-Conditioned Planning.}
While calibrated evidence provides a shared representation of heterogeneous recommendation signals, their relative utility may differ across users.
Agent-R introduces a \textbf{Planning Agent} to coordinate these signals based on user-level retrieval characteristics, rather than directly generating or ranking candidate items.
Specifically, we construct a structured diagnostic state:
\begin{equation}
\xi_u =
\left(
\xi_u^{\mathrm{hist}},
\xi_u^{\mathrm{path}},
\xi_u^{\mathrm{agr}},
\xi^{\mathrm{val}}
\right),
\label{eq:coordination_state}
\end{equation}
where the components summarize interaction history and preference alignment, pathway-level retrieval characteristics, cross-path agreement, and global pathway reliability, respectively.
These diagnostics capture the available recommendation evidence at the user level without exposing individual candidate identities or held-out relevance labels to the Planning Agent.

\paragraph{Evidence-Conditioned Coordination.}
Given $\xi_u$, a frozen instruction-following LLM produces a constrained coordination policy that adjusts the relative importance of recommendation evidence.
Rather than directly modifying candidate rankings, the policy conditions how calibrated evidence is evaluated:
\begin{equation}
\begin{aligned}
\mathbf{a}_u
&= A_{\mathrm{plan}}(\xi_u),
\quad \mathbf{a}_u\in\mathcal{A}_{\mathrm{coord}},\\
\eta_u(i)
&=
\left\langle
\mathcal{T}(\bar{\mathbf{w}},\mathbf{a}_u),
\widetilde{\mathbf{e}}_u(i)
\right\rangle,
\end{aligned}
\label{eq:agentic_evidence_coordination}
\end{equation}
where $\mathcal{A}_{\mathrm{coord}}$ denotes the constrained evidence-coordination space, $\bar{\mathbf{w}}$ is the global evidence reference, and $\mathcal{T}$ deterministically translates the coordination policy into user-conditioned evidence weights.
The resulting score $\eta_u(i)$ reflects both the candidate's evidence profile and the user's retrieval characteristics.

This design separates \emph{user-level evidence coordination} from \emph{item-level candidate selection}.
The Planning Agent controls the relative emphasis on individual recommendation pathways and shared evidence signals, while a deterministic Candidate Executor uses the coordinated scores to construct the candidate slate.
Implementation details of the diagnostic features and policy transformation are provided in Appendix~\ref{sec:appendix_evidence_coordination}.

\subsection{Evidence-Guided Candidate Adaptation}
\label{sec:candidate_adaptation}

\paragraph{Budgeted Candidate Adaptation.}
Given the coordinated evidence scores $\eta_u(i)$ from Section~\ref{sec:agentic_evidence_coordination}, Agent-R employs a deterministic \textbf{Candidate Executor} to translate evidence coordination into candidate selection.
The executor combines a reference recommendation pathway $R_u^{(0)}$ with an eligible pool of complementary candidates $\mathcal{P}_u^{\mathrm{aux}}$, constructing a candidate slate under a fixed budget $K$.
Specifically, it retains an optional prefix of the reference ranking, admits complementary candidates according to their coordinated evidence scores, and fills any remaining positions from the reference pathway.
The retention depth and admission budget are executor-level configurations rather than decisions generated by the Planning Agent.
This procedure allows complementary evidence to influence candidate consideration while maintaining a consistent selection process.
The resulting ordered slate $\sigma_u$ defines the candidate set $\mathcal{C}_u$ and provides an initial ranking prior for subsequent preference refinement.

\paragraph{Candidate Discovery and Displacement.}
Under a fixed candidate budget, introducing complementary candidates may displace items from the original recommendation slate.
Let $\mathcal{C}_u^{(0)}$ denote the original top-$K$ candidates of the reference pathway.
For a nonempty relevant-item set $Y_u$, the change in candidate availability can be decomposed exactly as
\begin{equation}
\Delta\mathrm{Avail}_u
=
\underbrace{
\frac{|Y_u\cap(\mathcal{C}_u\setminus\mathcal{C}_u^{(0)})|}{|Y_u|}
}_{\text{Relevant candidates discovered}}
-
\underbrace{
\frac{|Y_u\cap(\mathcal{C}_u^{(0)}\setminus\mathcal{C}_u)|}{|Y_u|}
}_{\text{Relevant candidates displaced}}.
\label{eq:candidate_discovery_displacement}
\end{equation}
This decomposition highlights that successful candidate adaptation depends on recovering more relevant items than it removes, rather than simply increasing candidate diversity.
The relevant-item set $Y_u$ is used only for evaluation and is unavailable during candidate selection.
Once the slate is constructed, Agent-R retains its candidate membership and delegates the final ordering to contextual preference refinement.
Detailed executor procedures are provided in Appendix~\ref{sec:appendix_candidate_adaptation}.

\subsection{Contextual Preference Refinement}
\label{sec:contextual_preference_refinement}

\paragraph{Structured Contextual Preference.}
While candidate adaptation determines which items are available, their initial ordering may not fully reflect individual user preferences.
Agent-R introduces a \textbf{Memory Agent} to capture contextual preference information from observed interactions, distinguishing recent interests from persistent behavioral patterns:
\begin{equation}
M_u = A_{\mathrm{mem}}(H_u,\mathcal{X}) = (M_u^{\mathrm{short}},M_u^{\mathrm{long}}).
\label{eq:contextual_user_memory}
\end{equation}
The Memory Agent uses a frozen LLM to construct compact textual representations of short-term preferences and long-term interests.
Unlike the aggregate retrieval diagnostics used by the Planning Agent, this memory provides semantic user context for evaluating individual candidates during preference refinement.

\paragraph{Evidence-Aware Contextual Ranking.}
Given the adapted candidate slate $\mathcal{C}_u$, a trainable \textbf{Ranking Agent} estimates contextual relevance by incorporating user memory, item attributes, and recommendation evidence inherited from candidate consideration.
For each candidate $i\in\mathcal{C}_u$, its contextual compatibility score is defined as
\begin{equation}
q_{\theta}(u,i) = F_{\theta}(M_u,x_i,\rho_{u,i},\operatorname{rank}_{\sigma_u}(i)),
\label{eq:contextual_compatibility}
\end{equation}
where $F_{\theta}$ denotes the LLM-based scoring model and $\rho_{u,i}$ captures available recommendation evidence, including retrieval provenance and pathway-level support.
The Ranking Agent evaluates candidates independently through non-generative inference, producing scalar relevance scores rather than directly generating recommendation lists.
By jointly considering user preferences and candidate-stage evidence, it can differentiate items with similar initial rankings but distinct contextual relevance.

\paragraph{Prior-Guided Preference Refinement.}
The adapted slate $\sigma_u$ also provides an initial ordering derived from heterogeneous recommendation evidence.
Rather than discarding this signal, Agent-R incorporates it as a ranking prior $p_u(i)=\phi(\operatorname{rank}_{\sigma_u}(i))$, where $\phi$ is a non-increasing rank-to-score transformation.
The final personalized preference score is
\begin{equation}
s_{\theta}(u,i) = \underbrace{p_u(i)}_{\text{Prior}} + \alpha\underbrace{\tanh(q_{\theta}(u,i))}_{\text{Contextual preference}},
\label{eq:contextual_preference_score}
\end{equation}
where $\alpha\geq 0$ controls the contribution of contextual preferences, and the bounded transformation limits the magnitude of the learned adjustment.
Candidates are subsequently sorted by $s_{\theta}(u,i)$ to obtain the final ranking $\pi_u$.

This formulation connects candidate-stage evidence with learned contextual preferences without requiring the initial ordering to be preserved.
The fusion strength is selected through validation, allowing the relative influence of the prior and contextual scores to vary across recommendation domains.
Importantly, preference refinement operates within the fixed candidate slate, improving ranking utilization without changing candidate availability.
Implementation details are provided in Appendix~\ref{sec:appendix_contextual_refinement}.

\subsection{Learning Personalized Ranking Decisions}
\label{sec:ranking_optimization}

\paragraph{Listwise Ranking Supervision.}
To align contextual preference scores with recommendation relevance, we train the Ranking Agent using listwise supervision over the adapted candidate slate.
For each eligible training user $u$, an observed relevant candidate $i_u^+\in\mathcal{C}_u$ serves as the supervision target, while the remaining candidates provide competing alternatives.
Using the prior-guided preference scores defined in Section~\ref{sec:contextual_preference_refinement}, we optimize
\begin{equation}
\mathcal{L}_{\mathrm{rank}}(\theta)
=
-\mathbb{E}_{u\sim\mathcal{U}_{\mathrm{rank}}^{\mathrm{tr}}}
\log
\frac{\exp(s_{\theta}^{\mathrm{tr}}(u,i_u^+)/\tau)}
{\sum_{j\in\mathcal{C}_u}\exp(s_{\theta}^{\mathrm{tr}}(u,j)/\tau)},
\label{eq:personalized_ranking_objective}
\end{equation}
where $s_{\theta}^{\mathrm{tr}}$ combines the fixed candidate-stage prior with learned contextual scores, and $\tau$ denotes the softmax temperature.
This objective learns to prioritize relevant candidates relative to the existing recommendation evidence.

\paragraph{Optimization and Inference.}
We fine-tune the Ranking Agent using LoRA and a scalar prediction head, while keeping the retrieval pathways and other agents frozen.
At inference, the learned contextual scores are combined with the candidate-stage prior to produce the final personalized ordering within the fixed candidate slate.
Training regularization, supervision construction, and model-selection details are provided in Appendix~\ref{sec:appendix_ranking_optimization}.

\section{Experiments}
\label{sec:exp}

\paragraph{Experimental Setup.}
We evaluate Agent-R on five recommendation benchmarks covering diverse domains, including Software, Industrial, DoubanBook, KuaiRec, and MicroLens. 
We compare with specialized recommenders, multi-route fusion methods, and LLM-based ranking baselines under the same chronological evaluation protocol. 
We report Recall@10/50 and NDCG@10/50, while complete dataset statistics, implementation details are provided in Appendix~\ref{app:experimental_setup}.

\subsection{RQ1: Overall Recommendation Effectiveness}

Table~\ref{tab:main_results} compares Agent-R with three categories of baselines: specialized recommendation models, individual recommendation pathways, and multi-route fusion methods.
Across five recommendation domains, Agent-R achieves strong overall performance, obtaining the best results on 18 out of 20 evaluation metrics.
Notably, Agent-R consistently improves Recall@10 over the strongest multi-route fusion baseline on each dataset, with an average relative improvement of 17.8\%.
These results demonstrate its effectiveness in translating heterogeneous recommendation evidence into personalized recommendations. More importantly, Agent-R generally outperforms conventional fusion methods that access the same five recommendation pathways, suggesting that the benefits extend beyond simply aggregating additional retrieval evidence.
For instance, on KuaiRec, Agent-R improves NDCG@10 from 0.0500 to 0.0615, representing a 23.0\% relative gain, while achieving an even larger relative improvement of 39.2\% on MicroLens.
The improvements also extend to Software, where NDCG@10 increases from 0.0782 to 0.0851.
Although individual baselines remain competitive on certain metrics, Agent-R delivers stronger overall recommendation quality across domains.
Furthermore, LLMRank consistently underperforms Agent-R, indicating that access to LLM reasoning and heterogeneous evidence alone does not ensure effective recommendation decisions.
Together, these findings support the value of coordinating recommendation evidence for candidate consideration and incorporating contextual preferences into final ranking decisions.

\begin{table*}[t]
\centering
\scriptsize
\setlength{\tabcolsep}{2.2pt}
\renewcommand{\arraystretch}{1.08}
\caption{
Overall recommendation performance across specialized recommendation models, single recommendation routes, and multi-route fusion methods.
\textbf{Single Routes} are the heterogeneous recommendation routes used by Agent-R, while \textbf{Multi-Route Fusion} methods receive the same five route outputs as Agent-R under the identical evaluation protocol.
The best result is shown in \textbf{bold}, and the second-best is \underline{underlined}.
}
\label{tab:main_results}

\resizebox{\textwidth}{!}{%
\begin{tabular}{ll*{14}{c}}
\toprule
\multirow{2}{*}{\textbf{Dataset}} & \multirow{2}{*}{\textbf{Metric}} & \multicolumn{3}{c}{\textbf{Specialized Rec}} & \multicolumn{5}{c}{\textbf{Single Routes}} & \multicolumn{5}{c}{\textbf{Multi-Route Fusion}} & \multicolumn{1}{c}{\textbf{Ours}} \\
\cmidrule(lr){3-5}\cmidrule(lr){6-10}\cmidrule(lr){11-15}\cmidrule(lr){16-16}
& & BPR & LightGCN & SGL & NCL & DiffRec & Qwen-Emb & Mem-Ret & Pop & RRF & CombMNZ & Val-W & LambdaMART & LLMRank & \textbf{Agent-R} \\
\midrule

\multirow{4}{*}{Software}
& R@10 & 0.1154 & 0.1199 & 0.1200 & 0.1230 & 0.1341 & 0.0139 & 0.0287 & 0.0608 & 0.1334 & 0.1239 & 0.1341 & \underline{0.1400} & 0.1253 & \textbf{0.1510} \\
& N@10 & 0.0642 & 0.0678 & 0.0685 & 0.0700 & 0.0762 & 0.0070 & 0.0152 & 0.0327 & 0.0721 & 0.0650 & 0.0762 & \underline{0.0782} & 0.0653 & \textbf{0.0851} \\
& R@50 & 0.2748 & 0.2809 & 0.2822 & 0.2865 & 0.2980 & 0.0439 & 0.0732 & 0.1818 & \underline{0.3040} & 0.3001 & 0.2980 & \underline{0.3040} & \underline{0.3040} & \textbf{0.3185} \\
& N@50 & 0.1006 & 0.1048 & 0.1057 & 0.1075 & 0.1142 & 0.0138 & 0.0253 & 0.0608 & 0.1115 & 0.1056 & 0.1142 & \underline{0.1160} & 0.1068 & \textbf{0.1240} \\
\midrule

\multirow{4}{*}{Industrial}
& R@10 & 0.0219 & 0.0339 & 0.0316 & 0.0330 & 0.0322 & 0.0142 & 0.0140 & 0.0212 & \underline{0.0398} & 0.0386 & 0.0368 & 0.0313 & 0.0350 & \textbf{0.0420} \\
& N@10 & 0.0121 & 0.0186 & 0.0179 & 0.0187 & 0.0177 & 0.0079 & 0.0076 & 0.0112 & \underline{0.0215} & 0.0212 & 0.0204 & 0.0189 & 0.0189 & \textbf{0.0229} \\
& R@50 & 0.0603 & 0.0814 & 0.0797 & 0.0800 & 0.0726 & 0.0365 & 0.0395 & 0.0509 & 0.0909 & \underline{0.0914} & 0.0905 & 0.0748 & 0.0909 & \textbf{0.0950} \\
& N@50 & 0.0208 & 0.0293 & 0.0288 & 0.0293 & 0.0267 & 0.0127 & 0.0131 & 0.0178 & \underline{0.0340} & 0.0331 & 0.0323 & 0.0287 & 0.0317 & \textbf{0.0348} \\
\midrule

\multirow{4}{*}{KuaiRec}
& R@10 & 0.0400 & 0.0314 & 0.0146 & 0.0266 & 0.0329 & 0.0039 & 0.0017 & 0.0141 & 0.0244 & 0.0252 & 0.0329 & \underline{0.0750} & 0.0312 & \textbf{0.0941} \\
& N@10 & 0.0146 & 0.0120 & 0.0065 & 0.0110 & 0.0147 & 0.0016 & 0.0007 & 0.0052 & 0.0090 & 0.0089 & 0.0147 & \underline{0.0500} & 0.0117 & \textbf{0.0615} \\
& R@50 & 0.1254 & 0.1248 & 0.1010 & 0.1185 & 0.1203 & 0.0178 & 0.0093 & 0.1032 & 0.1277 & 0.1258 & 0.1203 & \textbf{0.1365} & 0.1277 & \underline{0.1308} \\
& N@50 & 0.0334 & 0.0326 & 0.0251 & 0.0311 & 0.0333 & 0.0046 & 0.0023 & 0.0240 & 0.0322 & 0.0316 & 0.0333 & \underline{0.0632} & 0.0331 & \textbf{0.0695} \\
\midrule

\multirow{4}{*}{MicroLens}
& R@10 & 0.0181 & 0.0233 & 0.0227 & 0.0215 & 0.0230 & 0.0230 & 0.0190 & 0.0024 & \underline{0.0290} & 0.0289 & \underline{0.0290} & 0.0286 & 0.0278 & \textbf{0.0413} \\
& N@10 & 0.0084 & 0.0110 & 0.0105 & 0.0103 & 0.0106 & 0.0111 & 0.0095 & 0.0012 & \underline{0.0143} & \underline{0.0143} & 0.0142 & 0.0142 & 0.0132 & \textbf{0.0199} \\
& R@50 & 0.0634 & 0.0784 & 0.0790 & 0.0726 & 0.0704 & 0.0569 & 0.0442 & 0.0088 & 0.0850 & 0.0866 & \underline{0.0879} & 0.0766 & 0.0849 & \textbf{0.0934} \\
& N@50 & 0.0182 & 0.0229 & 0.0226 & 0.0213 & 0.0210 & 0.0186 & 0.0150 & 0.0025 & 0.0265 & 0.0268 & \underline{0.0272} & 0.0247 & 0.0257 & \textbf{0.0314} \\
\midrule

\multirow{4}{*}{DoubanBook}
& R@10 & 0.0129 & 0.0169 & 0.0000 & 0.0169 & 0.0135 & 0.0158 & 0.0023 & 0.0174 & 0.0208 & 0.0191 & \underline{0.0214} & 0.0169 & 0.0195 & \textbf{0.0231} \\
& N@10 & 0.0074 & 0.0086 & 0.0000 & 0.0086 & 0.0066 & 0.0081 & 0.0014 & 0.0096 & 0.0100 & 0.0098 & \textbf{0.0130} & 0.0090 & 0.0112 & \underline{0.0115} \\
& R@50 & 0.0551 & 0.0574 & 0.0073 & 0.0585 & 0.0518 & 0.0360 & 0.0113 & 0.0512 & \underline{0.0636} & 0.0619 & 0.0625 & 0.0478 & \underline{0.0636} & \textbf{0.0653} \\
& N@50 & 0.0163 & 0.0173 & 0.0015 & 0.0176 & 0.0149 & 0.0125 & 0.0032 & 0.0170 & 0.0192 & 0.0191 & \underline{0.0208} & 0.0157 & 0.0201 & \textbf{0.0215} \\
\bottomrule
\end{tabular}%
}
\end{table*}

\subsection{RQ2: Disentangling Candidate Consideration and Preference Refinement}

Table~\ref{tab:component_ablation} examines the contributions of Agent-R's key components to candidate coverage and personalized ranking.
Removing candidate adaptation consistently reduces Recall@50, from 0.3185 to 0.2980 on Software and from 0.0950 to 0.0800 on Industrial, accompanied by declines in ranking quality.
These results highlight the importance of incorporating complementary recommendation evidence to expand the set of relevant candidates available for downstream decisions.
In contrast, removing the Ranking Agent leaves Recall@50 unchanged, as the candidate slate remains fixed, but reduces NDCG@10 from 0.0851 to 0.0790 on Software.
The smaller yet consistent decline on Industrial further suggests that the benefits of contextual ranking vary across domains.
Together, these ablations illustrate the distinct roles of candidate consideration in improving availability and preference refinement in prioritizing available candidates.

Additional ablations examine how contextual memory and existing ranking signals contribute to preference refinement.
Removing user memory reduces NDCG@10 on both datasets, indicating that structured preference information provides useful context beyond retrieval evidence.
Removing the ranking prior leads to a more pronounced degradation, particularly on Industrial, where NDCG@10 decreases from 0.0229 to 0.0164.
These findings suggest that combining contextual preference modeling with candidate-stage ranking evidence can improve personalized decisions, although the relative benefits of these signals remain domain-dependent.

\begin{table}[t]
\centering
\scriptsize
\renewcommand{\arraystretch}{1.0}
\caption{
Ablation study of Agent-R on Software and Industrial, examining the contributions of candidate adaptation, contextual ranking, user memory, and candidate-stage ranking priors.
}

\label{tab:component_ablation}

\resizebox{0.9\columnwidth}{!}{%
\begin{tabular}{lcccccccc}
\toprule
\multirow{2}{*}{\textbf{Variant}}
& \multicolumn{4}{c}{\textbf{Software}}
& \multicolumn{4}{c}{\textbf{Industrial}} \\
\cmidrule(lr){2-5}\cmidrule(lr){6-9}
& \textbf{N@10} & \textbf{R@10} & \textbf{N@50} & \textbf{R@50}
& \textbf{N@10} & \textbf{R@10} & \textbf{N@50} & \textbf{R@50} \\
\midrule
\textbf{Full Agent-R}
& \textbf{0.0851} & \textbf{0.1510} & \textbf{0.1240} & 0.3185
& \textbf{0.0229} & \textbf{0.0420} & \textbf{0.0348} & 0.0950 \\
w/o Memory
& 0.0836 & 0.1486 & 0.1229 & 0.3185
& 0.0205 & 0.0409 & 0.0328 & 0.0950 \\
w/o Candidate Adapt.
& 0.0835 & 0.1484 & 0.1185 & 0.2980
& 0.0197 & 0.0349 & 0.0298 & 0.0800 \\
w/o Ranking
& 0.0790 & 0.1404 & 0.1198 & 0.3185
& 0.0220 & 0.0399 & 0.0344 & 0.0950 \\
w/o Prior Anchor
& 0.0812 & 0.1393 & 0.1221 & 0.3185
& 0.0164 & 0.0290 & 0.0309 & 0.0950 \\
\bottomrule
\end{tabular}%
}
\end{table}

\subsection{RQ3: Do Heterogeneous Routes Provide Complementary Recommendation Evidence?}

\begin{figure}[t]
    \centering
    \includegraphics[width=0.9\columnwidth]{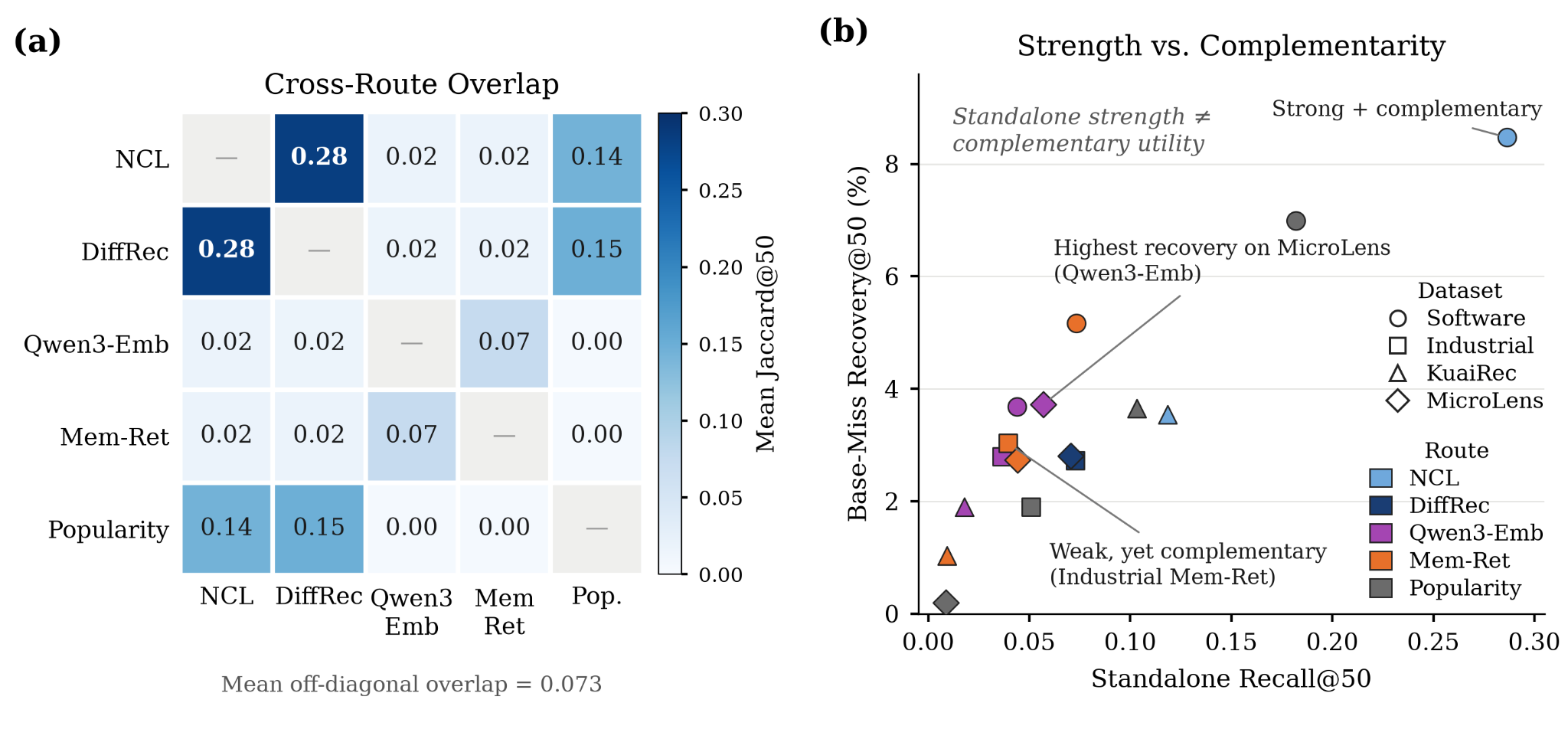}
    \caption{
Complementarity analysis of the heterogeneous recommendation routes used by Agent-R.
(a) Different routes exhibit low overlap, suggesting that they explore partially distinct candidate regions.
(b) Standalone route strength does not necessarily imply complementary utility: even weaker routes can recover relevant items missed by the base recommender.
}
    \label{fig:route_complementarity}
\end{figure}

Figure~\ref{fig:route_complementarity} examines whether the multiple recommendation routes in Agent-R contribute genuinely complementary evidence or largely redundant candidates.
Figure~\ref{fig:route_complementarity}(a) shows that the routes have low pairwise overlap, with a mean off-diagonal Jaccard@50 of only 0.073.
Even the two collaborative routes, NCL and DiffRec, overlap by only 0.28, while semantic and memory-oriented routes exhibit much smaller overlap with collaborative routes, often around 0.02.
This indicates that the route pool does not merely replicate the same candidate set, but instead explores partially distinct regions of the recommendation space.

More importantly, complementary utility is not determined by standalone route strength.
Figure~\ref{fig:route_complementarity}(b) shows that routes with weaker individual Recall@50 can still make valuable contributions by recovering relevant items missed by the base recommender.
For example, on MicroLens, Qwen3-Emb achieves only 0.0569 standalone Recall@50, yet contributes the highest base-miss recovery among all routes on that dataset (3.72\%).
Similarly, on Industrial, Mem-Ret remains complementary despite weaker standalone performance than the collaborative routes.
These cases suggest that route selection should not be based solely on individual ranking accuracy, since weaker routes may still provide useful evidence that is absent from stronger recommenders.

This complementary structure also creates substantial headroom for coordinated candidate construction.
The oracle union of the heterogeneous routes improves Recall@50 over the selected base route by 47.8\%, 98.1\%, 58.7\%, and 95.3\% on Software, Industrial, KuaiRec, and MicroLens, respectively.
Taken together, these results show that the value of multi-path recommendation lies not simply in adding more routes, but in leveraging routes that expose different relevant candidates.
This observation motivates Agent-R's evidence coordination mechanism, which explicitly reasons over heterogeneous recommendation evidence to construct a more effective candidate set.

\subsection{RQ4: From Candidate Discovery to Ranking Utility}
\label{sec:discovery_to_decision}

While heterogeneous recommendation pathways provide complementary candidate evidence, improved candidate coverage does not necessarily translate into better final recommendations.
To examine this distinction, we compare the original backbone slate ($C_{\mathrm{base}}$) with the adapted slate ($C_{\mathrm{adapt}}$), and investigate how contextual preference refinement utilizes newly introduced candidates ($C_{\mathrm{new}} = C_{\mathrm{adapt}} \setminus C_{\mathrm{base}}$).
All comparisons use the full test population with 10,000-resample paired bootstrap evaluation.

As shown in Table~\ref{tab:discovery_to_decision}, candidate adaptation significantly improves Recall@50 across all four datasets, introducing 157--1,792 previously missing relevant items.
These newly discovered relevant items demonstrate that heterogeneous recommendation evidence can expose meaningful opportunities beyond the original candidate slate.
However, these opportunities are not automatically reflected in the final ranking.
Under the inherited prior, only 2.2\% and 12.6\% of newly discovered relevant items reach the Top-10 on Software and Industrial, respectively.
Contextual preference refinement improves the prioritization of these candidates, particularly on KuaiRec, where their Top-10 placement increases from 0\% to 68.2\%.
Moreover, newly introduced items account for a substantial portion of the NDCG@10 improvements attributable to candidate adaptation, contributing +0.0079 of the +0.0095 gain on KuaiRec and +0.0041 of +0.0052 on MicroLens.

Importantly, the relationship between candidate discovery and ranking refinement is not uniformly synergistic.
Their interaction is positive on KuaiRec and MicroLens, negative on Software, and statistically insignificant on Industrial.
Contextual refinement also improves the prioritization of previously available candidates, indicating that its benefits extend beyond newly discovered items.
These findings highlight the distinct but complementary roles of the two decision processes: candidate adaptation expands relevant opportunities, while contextual preference refinement improves their utilization.
The observed interactions are evaluation-level effects rather than causal evidence of synergy, since the rankers are trained on adapted candidate distributions.

\begin{table*}[t]
\centering
\scriptsize
\setlength{\tabcolsep}{10pt}
\renewcommand{\arraystretch}{1.12}
\caption{
\textbf{From candidate discovery to ranking utility.}
$\Delta$R@50: candidate-coverage gain from multi-path adaptation.
New Rel.: number of newly introduced ground-truth relevant items.
Top-10 (\%): percentage of these items ranked in the final Top-10 under the inherited prior $\rightarrow$ Agent-R.
$\Delta$N@10: effect of candidate adaptation with contextual residual ranking.
New-Item: exact NDCG@10 contribution of newly introduced relevant items, before accounting for removed candidates and shared-item rank changes.
Interaction: difference in residual-ranking gains between adapted and base slates.
$^{*}$: 95\% paired-bootstrap confidence interval excludes zero.
}
\label{tab:discovery_to_decision}
\begin{tabular}{lcccccc}
\toprule
\multirow{2}{*}{Dataset}
& \multicolumn{3}{c}{Candidate Discovery}
& \multicolumn{3}{c}{Ranking Utility (N@10)} \\
\cmidrule(lr){2-4}\cmidrule(lr){5-7}
& $\Delta$R@50 & New Rel. & Top-10 (\%)
& $\Delta$N@10 & New-Item & Interaction \\
\midrule
Software   & $+0.0204^{*}$ & 1,234 & 2.2 $\rightarrow$ 10.6  & $+0.0016^{*}$ & $+0.0018^{*}$ & $-0.0011^{*}$ \\
Industrial & $+0.0151^{*}$ & 198   & 12.6 $\rightarrow$ 13.7 & $+0.0032^{*}$ & $+0.0021^{*}$ & $-0.0001$ \\
KuaiRec    & $+0.0105^{*}$ & 157   & 0.0 $\rightarrow$ 68.2  & $+0.0095^{*}$ & $+0.0079^{*}$ & $+0.0087^{*}$ \\
MicroLens  & $+0.0208^{*}$ & 1,792 & 16.4 $\rightarrow$ 27.6 & $+0.0052^{*}$ & $+0.0041^{*}$ & $+0.0012^{*}$ \\
\bottomrule
\end{tabular}
\end{table*}

\subsection{RQ5: How Does Contextual Preference Refinement Interact with Ranking Priors?}

\begin{figure}[t]
    \centering
    \includegraphics[width=\columnwidth]{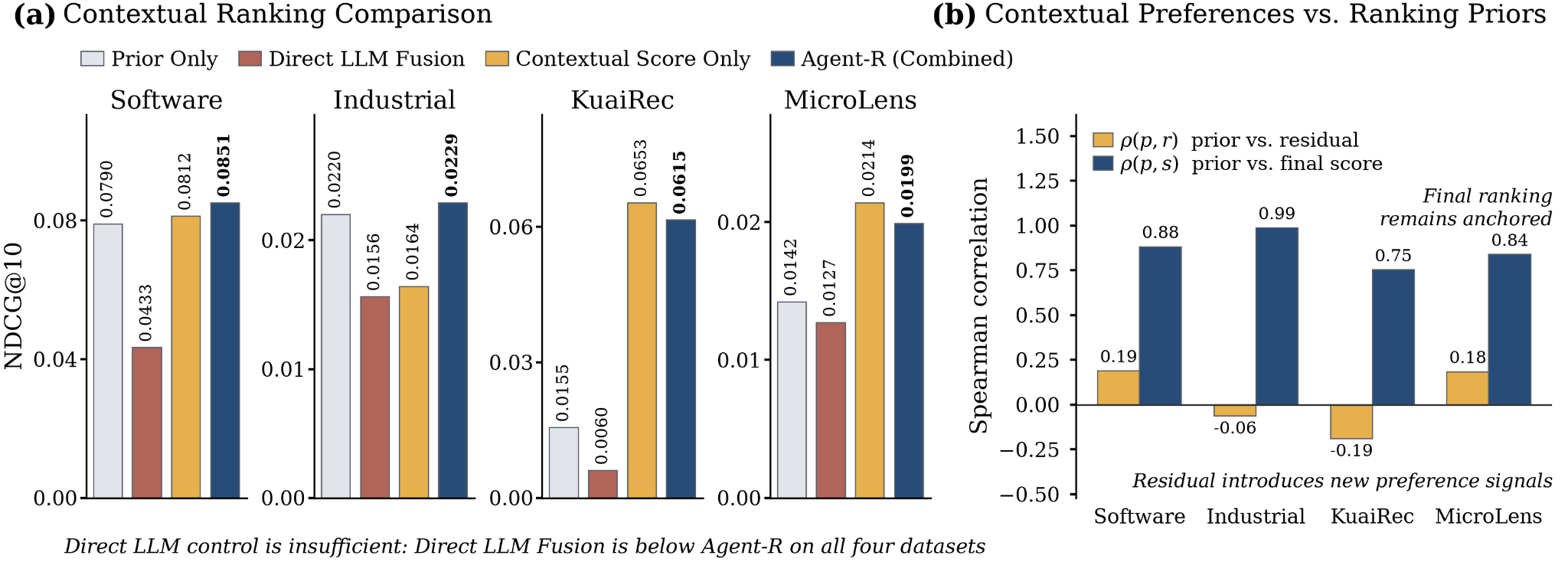}
    \caption{
    Analysis of contextual preference refinement and ranking priors.
    (a) Comparison of prior-only ranking, direct LLM fusion, contextual-only ranking, and their combination in Agent-R.
    (b) Spearman correlations between the ranking prior, contextual adjustments, and final scores, illustrating their distinct contributions to personalized ranking.
    }
    \label{fig:agency_allocation}
\end{figure}

Figure~\ref{fig:agency_allocation} examines how contextual preference refinement interacts with existing recommendation signals.
As shown in Figure~\ref{fig:agency_allocation}(a), Agent-R consistently outperforms Direct LLM Fusion across all four datasets, indicating that directly combining heterogeneous evidence through LLM-based decisions does not necessarily yield effective personalized rankings.
Compared with prior-only ranking, Agent-R also achieves consistent improvements, particularly on KuaiRec, where NDCG@10 increases from 0.0155 to 0.0615.
However, the contribution of prior-guided refinement varies across domains.
Combining contextual scores with the ranking prior improves NDCG@10 on Software and Industrial, whereas contextual scores alone achieve stronger results on KuaiRec and MicroLens.
These findings highlight the importance of contextual preference modeling while suggesting that the value of existing ranking priors is domain-dependent.

Figure~\ref{fig:agency_allocation}(b) further examines the relationship between contextual preference adjustments and the inherited ranking prior.
The weak Spearman correlations between the prior and contextual scores ($\rho(p,r)\in[-0.19,0.19]$) indicate that contextual refinement does not simply reproduce the original ordering.
Meanwhile, the combined scores remain strongly correlated with the prior ($\rho(p,s)\in[0.75,0.99]$), reflecting the influence of existing recommendation evidence on final decisions.
Importantly, such correlation does not imply that stronger prior dependence always improves ranking quality.
Together, these results suggest that contextual preference refinement provides additional ranking information whose effective integration with existing recommendation evidence depends on the domain.

\subsection{RQ6: How Are Recommendation Failures Addressed Across Decision Stages?}

\begin{figure}[t]
    \centering
    \includegraphics[width=\columnwidth]{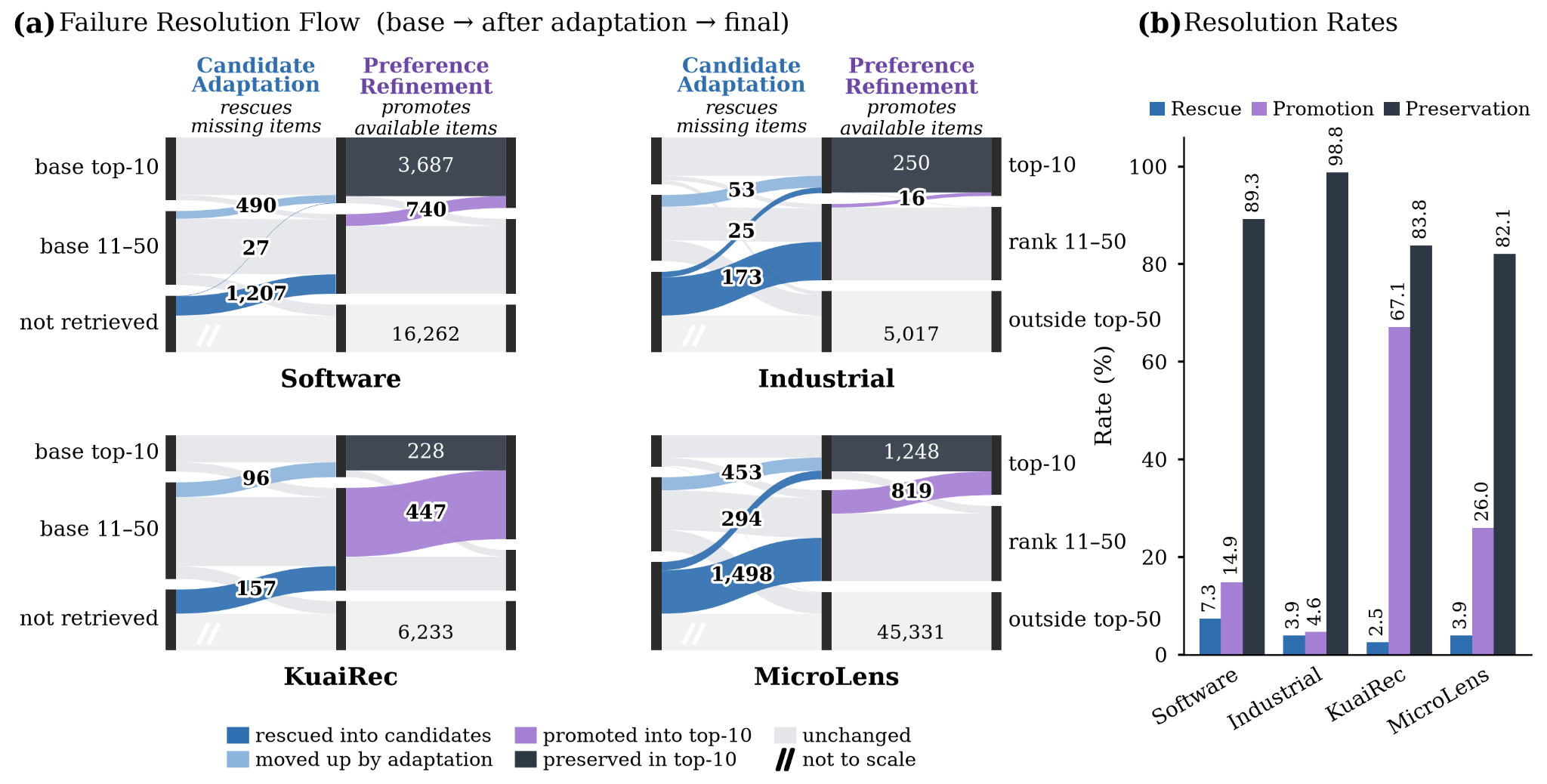}
    \caption{
    Recommendation failure resolution across decision stages.
    (a) Transitions of relevant items from the backbone ranking through candidate adaptation to final personalized ranking.
    (b) Resolution rates showing how candidate adaptation recovers missing relevant items, contextual refinement promotes under-ranked candidates, and Agent-R retains previously successful top-10 recommendations.
    }
    \label{fig:failure_resolution}
\end{figure}

Figure~\ref{fig:failure_resolution} traces how relevant items transition from the original backbone ranking through candidate adaptation to the final personalized recommendations.
As illustrated in Figure~\ref{fig:failure_resolution}(a), the two decision stages address distinct sources of recommendation failure.
Candidate adaptation recovers relevant items excluded from the original top-50 slate, expanding the opportunities available for recommendation.
Contextual preference refinement further addresses prioritization failures by promoting relevant but under-ranked candidates into the final top-10.
This effect is particularly evident on KuaiRec and MicroLens, where 67.1\% and 26.0\% of previously under-ranked relevant items are promoted, respectively.

Importantly, improving recommendation decisions also requires retaining previously successful outcomes.
Figure~\ref{fig:failure_resolution}(b) shows that Agent-R preserves 89.3\% and 98.8\% of existing top-10 relevant items on Software and Industrial, respectively, with preservation rates exceeding 80\% across all four datasets.
These results reveal that the benefits of Agent-R extend beyond candidate discovery or aggressive reranking: candidate consideration recovers missing opportunities, while contextual preference refinement improves their prioritization without broadly disrupting previously successful recommendations.

\section{Conclusion}
\label{sec:conclusion}

In this paper, we presented \textbf{Agent-R}, an agentic multi-path recommendation framework that translates heterogeneous recommendation evidence into personalized decisions through two complementary processes: \textbf{candidate consideration} and \textbf{contextual preference refinement}.
Agent-R coordinates evidence from specialized recommendation pathways to adapt candidate selection, while leveraging user memory and contextual information to improve the prioritization of selected items.
Extensive experiments across diverse recommendation domains demonstrate improvements in candidate coverage and ranking quality.
Further analyses reveal that heterogeneous pathways create complementary candidate opportunities, while contextual preference refinement helps translate these opportunities into effective recommendations and improves the ranking of existing candidates.
Our findings highlight a central insight for agentic recommendation: the value of LLM agents lies not simply in accessing richer recommendation evidence, but in effectively translating that evidence into personalized decisions.

\bibliography{iclr2027_conference}
\bibliographystyle{iclr2027_conference}

\clearpage

\appendix
\section*{Appendix}

\section{Related Work}
\label{app:related_work}

\subsection{LLM-based Agentic Recommendation}
\label{sec:rw_llm_rec}

Large language models (LLMs) have become an important direction for advancing recommender systems through semantic understanding, instruction following, and natural-language interaction.
Early studies explore LLMs as recommendation models by reformulating recommendation tasks as language generation or instruction following problems.
P5~\cite{geng2022recommendation} and OpenP5~\cite{xu2024openp5} unify recommendation tasks under a text-to-text learning paradigm, while TALLRec~\cite{bao2023tallrec}, LLM4Rec~\cite{zhu2024collaborative}, LLaRA~\cite{liao2024llara}, and related approaches investigate adapting LLMs to sequential recommendation, personalization, and ranking~\cite{yang2024sequential,lin2024bridging}.
Another line of work enhances conventional recommenders through semantic augmentation, user profiling, and representation alignment~\cite{yu2024ra,li2024calrec}.
Methods such as LLMRec~\cite{wei2024llmrec}, RLMRec~\cite{ren2024representation}, and LLM-enhanced collaborative filtering~\cite{kim2024large} incorporate language-derived knowledge into existing recommendation models.
Recent studies further investigate LLM reasoning and generalization for personalized recommendation~\cite{tsai2024leveraging,jiang2025large}.
Within this direction, $R^{4}$ec~\cite{gu2025r} iteratively reflects on and refines recommendation knowledge, while TrackRec~\cite{xia2025trackrec} alternates feedback between a preference-reasoning generator and a validator to improve recommendation-oriented reasoning.
LaRec~\cite{xia2026larec} explores personalized latent reasoning for generative recommendation, addressing the cost of explicit reasoning while representing diverse user interests.

Beyond improving individual LLM predictions, recent research has increasingly examined how reasoning can be organized across specialized agents and computational roles.
Learning to Deliberate~\cite{yang2025learning} investigates adaptive control of deliberation, and UnityMAS-O~\cite{chen2026unitymas} studies workflow-level multi-agent optimization.
These developments provide a broader perspective on organizing complementary capabilities within agentic systems.
In recommendation, RecAgent~\cite{wang2023recagent}, InteRecAgent~\cite{huang2025recommender}, and Agent4Rec~\cite{zhang2024generative} introduce planning, interaction, and autonomous decision-making, while AgentCF~\cite{zhang2024agentcf} and MACRec~\cite{wang2024macrec} investigate collaboration among multiple agents.
Memory-oriented agents further explore long-term personalization~\cite{wang2024recmind}, alongside broader discussions of agentic recommendation paradigms~\cite{huang2025towards,maragheh2025future}.

An important aspect of agentic recommendation is identifying which historical information is useful for current decisions.
HiT-LBM~\cite{xia2025hierarchical} uses hierarchical tree search to extract evolving interests from lifelong user behaviors.
Related research on agent memory further examines the usefulness and preservation of retrieved information.
RaMem~\cite{yang2026ramem} restores the episodic conditions of retrieved memories to assess their contextual validity, while ReM-MoA~\cite{ping2026rem} ranks and routes stored reasoning traces to retain useful information across agent layers.
Memory retrieval for changing preferences~\cite{qin2026memory} likewise selects historical evidence according to its utility for inferring the user's preference state.
These studies highlight the distinction between retrieving historical information and identifying contextually useful evidence for downstream decisions.

Recent retrieval-augmented recommendation frameworks further connect agent capabilities with external recommendation knowledge.
CRAG~\cite{zhu2025collaborative} incorporates collaborative retrieval into conversational recommendation, ARAG~\cite{maragheh2025arag} coordinates specialized agents for retrieval-augmented personalized ranking, and MixRAGRec~\cite{wang2026mixture} employs multi-agent coordination over heterogeneous knowledge-graph retrieval experts.
Together, these studies establish the potential of LLM agents for incorporating complementary knowledge and personalized context into recommendation.
Agent-R builds on these advances by organizing heterogeneous recommendation evidence into two complementary decision processes: candidate consideration and contextual preference refinement.

\subsection{Multi-Route Fusion for Recommendation}
\label{sec:rw_fusion}

Modern recommender systems combine multiple retrieval pathways or ranking experts to exploit complementary recommendation signals.
Traditional approaches aggregate outputs through score-based fusion, including CombSUM and CombMNZ~\citep{fox1994combination}, or rank-based methods such as Reciprocal Rank Fusion (RRF)~\citep{cormack2009reciprocal}.
Learning-based approaches further optimize combinations of heterogeneous ranking features, with methods such as LambdaMART~\citep{burges2010ranknet,wu2010adapting}.
Multi-stage architectures also employ complementary candidate generators before downstream ranking~\citep{covington2016deep}.
Recent studies investigate multi-channel retrieval through global or personalized fusion, adaptive channel weighting, and ranking over multiple candidate sources~\citep{huang2025comprehensive,zhang2025optimizing,huang2025unleashing,gaydhani2026unified,yang2025comprehensive}.
At the representation level, FITMM~\citep{yang2025fitmm} and Structured Spectral Reasoning~\citep{yang2025structured} investigate frequency-aware integration of multimodal recommendation signals, addressing redundancy and modality reliability.
These approaches improve how heterogeneous information is represented or combined, providing complementary foundations for integrating specialized recommendation pathways.

Recent work has further introduced LLMs into candidate retrieval and multi-route coordination.
QuEREC~\citep{han2025rethinking} combines LLM-generated personalized queries and semantic retrieval with collaborative recommendation through a parallel architecture.
RoutePO~\citep{zheng2026routepo} learns personalized LLM-based routing policies to coordinate heterogeneous recall channels.
Beyond conventional multi-channel recommendation, OCG-Agent~\citep{shi2025answering} investigates agentic candidate generation for narrative-driven recommendation queries, while RRCM~\citep{li2026rrcm} optimizes retrieval over collaborative and meta memories using downstream ranking feedback.
These approaches highlight the importance of connecting retrieval decisions with subsequent recommendation quality.
A related concern arises in broader agentic systems, where the usefulness of intermediate evidence must be assessed in relation to downstream outcomes.
AgentAuditor~\citep{yang2026auditing} evaluates branch-level evidence in reasoning trees, while OASES~\citep{zhang2026oases} investigates outcome-aligned search and evaluation through co-training.
Although these approaches address different tasks, they illustrate the broader distinction between acquiring intermediate evidence and effectively utilizing it in final decisions.

LLMs have also been investigated as direct ranking and fusion models through recommendation judgment~\citep{bao2023tallrec}, zero-shot ranking~\citep{hou2024large}, listwise reranking~\citep{sun2023chatgpt}, and LLM-based ranking frameworks~\citep{yue2023llamarec}.
TourRank~\citep{chen2025tourrank} organizes LLM-based document ranking into tournament-style groups and aggregates results across tournaments, illustrating how structured comparison can balance ranking quality, input-order robustness, and inference cost.
While existing approaches advance retrieval coordination, recommendation augmentation, and LLM-based ranking, Agent-R focuses on a setting in which specialized recommendation pathways already provide heterogeneous candidate evidence.
Rather than treating candidate retrieval and contextual ranking as isolated objectives, Agent-R distinguishes \emph{which candidates should be considered} from \emph{how the selected candidates should be prioritized}, coordinating multi-path evidence for candidate adaptation and learning contextual preferences for the resulting slate.

\section{Method}
\label{app:method}

\subsection{Evidence Construction and Calibration Details}
\label{sec:appendix_evidence}

\paragraph{Candidate Evidence Construction.}
Given the recommendation pathways $\mathcal{R}_u$, Agent-R selects a reference ranking $R_u^{(0)}$ based on validation performance and constructs a bounded complementary candidate pool from the remaining pathways.
Candidate evidence incorporates pathway-specific ranking signals, cross-path agreement, and historical preference compatibility derived from user interactions and item attributes.
These features are constructed independently of the LLM-generated memory used for contextual ranking.

\paragraph{Evidence Calibration.}
To account for differences in evidence distributions, we apply channel-wise isotonic regression using observed relevance from validation candidate--user pairs.
For each evidence channel $j$, we estimate a monotonic calibration function:
\begin{equation}
g_j^{*} = \arg\min_{g\in\mathcal{G}_{\uparrow}}
\sum_{(u,i)\in\mathcal{V}_{\mathrm{cand}}}
\left(y_{u,i}-g(e_{u,j}(i))\right)^2,
\label{eq:evidence_calibration}
\end{equation}
where $\mathcal{G}_{\uparrow}$ denotes non-decreasing functions and $y_{u,i}$ is the observed relevance label.
The resulting calibrated representation $\widetilde{\mathbf{e}}_u(i)$ applies these transformations channel-wise, retaining identity mappings when calibration is unavailable.
This procedure aligns individual evidence signals with observed relevance without assuming a jointly calibrated relevance probability.

\paragraph{Global Evidence Reference.}
A global evidence-weight vector $\bar{\mathbf{w}}$ is established through validation-based recommendation evaluation.
It provides a shared reference for combining calibrated evidence channels before user-conditioned adaptation by the Planning Agent.
The resulting weights are subsequently used by the Candidate Executor for deterministic candidate selection.

\subsection{Planning Diagnostics and Coordination Policy}
\label{sec:appendix_evidence_coordination}

\paragraph{Retrieval Diagnostics.}
The Planning Agent receives a structured user-level diagnostic state $\xi_u$ comprising interaction history and preference alignment, pathway-level retrieval characteristics, cross-path agreement, and global pathway reliability estimated from validation data.
These diagnostics summarize heterogeneous recommendation evidence without exposing individual candidate identities or held-out relevance labels.

\paragraph{Constrained Evidence Coordination.}
A frozen instruction-following LLM generates user-conditioned coordination policies through a structured prompting interface.
The policy controls six evidence components, comprising four auxiliary recommendation pathways, cross-path agreement, and historical preference compatibility.
Each component receives a discrete adjustment indicating whether its contribution should increase, decrease, or remain unchanged relative to the global evidence reference.

Let $\boldsymbol{\delta}_u$ denote the corresponding positive multiplicative adjustments, with neutral values assigned to uncontrolled channels.
The adapted evidence weights are computed as
\begin{equation}
\mathbf{w}_u =
\frac{\|\bar{\mathbf{w}}\|_1}
{\|\bar{\mathbf{w}}\odot\boldsymbol{\delta}_u\|_1}
\left(\bar{\mathbf{w}}\odot\boldsymbol{\delta}_u\right),
\label{eq:appendix_coordination_weights}
\end{equation}
where $\odot$ denotes element-wise multiplication.
This transformation preserves the total evidence weight while adjusting the relative contribution of individual channels.
If the generated policy is invalid or cannot be parsed, Agent-R falls back to the global reference weights.

\subsection{Candidate Executor Implementation}
\label{sec:appendix_candidate_adaptation}

\paragraph{Evidence-Guided Candidate Selection.}
Given the reference ranking $R_u^{(0)}$ and complementary candidate pool $\mathcal{P}_u^{\mathrm{aux}}$, the Candidate Executor constructs a fixed-budget slate using coordinated evidence scores $\eta_u(i)$.
The procedure is controlled by a reference retention depth $h$ and a complementary admission budget $b$, both specified independently of the Planning Agent.
The executor first retains the top-$h$ reference candidates, denoted by $B_u$, and then selects up to $b$ eligible complementary candidates with the highest coordinated evidence scores, subject to the remaining slate capacity.
Candidates already included in $B_u$ are excluded from admission, with deterministic tie-breaking applied during selection.

\paragraph{Slate Construction.}
Let $\mathcal{A}_u^{\downarrow\eta}$ denote the admitted candidates ordered by their coordinated evidence scores.
The final ordered slate is constructed as
\begin{equation}
\sigma_u = \operatorname{Complete}_{K}\left(B_u\Vert\mathcal{A}_u^{\downarrow\eta};R_u^{(0)}\right),
\label{eq:executor_slate_construction}
\end{equation}
where $\Vert$ denotes ordered concatenation and $\operatorname{Complete}_{K}$ fills remaining positions with previously unselected reference candidates in their original order.
Duplicate items are removed, yielding $\mathcal{C}_u=\operatorname{set}(\sigma_u)$, with $|\mathcal{C}_u|=K$ when sufficient candidates are available.

The executor supports different degrees of candidate adaptation, including configurations without mandatory reference retention ($h=0$).
Its output preserves candidate ordering, retrieval provenance, and supporting recommendation evidence for subsequent contextual preference refinement.

\subsection{Contextual Preference Modeling Details}
\label{sec:appendix_contextual_refinement}

\paragraph{Structured User Memory.}
The Memory Agent employs a frozen LLM to summarize observed interactions and item attributes into short-term and long-term preference representations, $M_u=(M_u^{\mathrm{short}},M_u^{\mathrm{long}})$.
These compact textual representations capture recent interests and persistent preference patterns, respectively.
Memory construction is independent of the Planning Agent, and the resulting representations are used exclusively for contextual ranking.

\paragraph{Candidate-Level Ranking Representation.}
For each candidate $i\in\mathcal{C}_u$, the Ranking Agent receives a serialized input $z_{u,i}$ comprising user memory $M_u$, item attributes $x_i$, candidate-stage evidence $\rho_{u,i}$, and the candidate's position in the adapted slate $\sigma_u$.
The evidence includes available retrieval provenance, within-path rankings, cross-path agreement, and candidate admission information.

The Ranking Agent maps this contextual representation to a scalar compatibility score:
\begin{equation}
q_{\theta}(u,i)
=
\operatorname{ScoreHead}_{\theta}\left(f_{\theta}(z_{u,i})\right),
\label{eq:contextual_ranking_head}
\end{equation}
where $f_{\theta}$ denotes the pretrained language model backbone and $\operatorname{ScoreHead}_{\theta}$ produces a scalar relevance score from its hidden representations.
In our implementation, the scoring head applies normalization and a linear projection to the final non-padding token representation.
Each user--candidate pair is evaluated independently through non-generative inference, with relative preferences learned through listwise ranking supervision.

\paragraph{Ranking Prior and Contextual Fusion.}
The candidate-stage prior is derived from the adapted slate ordering rather than the raw prediction scores of individual recommendation pathways.
A non-increasing rank-to-score mapping converts candidate positions into prior scores, which are combined with learned contextual compatibility according to Eq.~\ref{eq:contextual_preference_score}.
The prior mapping and inference-time fusion coefficient are selected using development-set ranking performance.
This allows contextual preferences to revise candidate priorities while keeping the candidate set fixed.

\subsection{Ranking Training and Optimization Details}
\label{sec:appendix_ranking_optimization}

\paragraph{Ranking Supervision.}
The Ranking Agent is trained on users whose adapted candidate slates contain at least one observed relevant item.
Given the training relevance set $Y_u^{\mathrm{tr}}$, the eligible users are defined as
\begin{equation}
\mathcal{U}_{\mathrm{rank}}^{\mathrm{tr}}=\{u:Y_u^{\mathrm{tr}}\cap\mathcal{C}_u\neq\emptyset\}.
\label{eq:ranking_supervision}
\end{equation}
For each eligible user, one relevant candidate $i_u^+\in Y_u^{\mathrm{tr}}\cap\mathcal{C}_u$ is selected as the supervision target.
The listwise objective considers the complete candidate slate, without additional negative sampling.
Users without relevant candidates in their slates are excluded from ranking training.

\paragraph{Training Objective and Optimization.}
We optimize the Ranking Agent using the listwise objective in Eq.~\ref{eq:personalized_ranking_objective}, supplemented by a lightweight contextual score regularizer:
\begin{equation}
\mathcal{L}(\theta)=\mathcal{L}_{\mathrm{rank}}(\theta)+\beta\,\mathbb{E}_{u\sim\mathcal{U}_{\mathrm{rank}}^{\mathrm{tr}}}\left[\frac{1}{K}\sum_{i\in\mathcal{C}_u}q_{\theta}(u,i)^2\right],
\label{eq:appendix_ranking_objective}
\end{equation}
where $\beta$ controls regularization strength.
The regularizer discourages excessive contextual score magnitudes without explicitly constraining changes to the candidate-stage ranking.
Training updates the LoRA parameters and scalar prediction head, while keeping the retrieval pathways and other agents frozen.
The training-time fusion coefficient $\alpha_{\mathrm{tr}}$ remains fixed.

\paragraph{Inference and Evaluation.}
After training, the prior mapping $\phi$ and inference-time fusion coefficient $\alpha$ are selected using development-set ranking performance.
The Ranking Agent independently scores candidates and produces the final ordering according to Eq.~\ref{eq:contextual_preference_score}.
Since candidate membership remains unchanged, Recall@$K$ is invariant to reordering, whereas ranking-sensitive metrics and Recall@$k$ for $k<K$ may change.
Evaluation uses the full test population, including users without relevant candidates in their adapted slates.

\section{Experiments}
\label{app:exp}

We provide supplementary experimental details and analyses of Agent-R, covering heterogeneous recommendation evidence, candidate adaptation, contextual preference refinement, route robustness, and inference efficiency.

\subsection{Experimental Setup}
\label{app:experimental_setup}

\paragraph{Datasets.}
We evaluate Agent-R on five recommendation datasets spanning different domains: Software, Industrial, KuaiRec, MicroLens, and DoubanBook.
Software and Industrial are derived from Amazon review datasets, while the remaining datasets cover video and book recommendation scenarios.
Table~\ref{tab:dataset_statistics} summarizes their statistics.
We adopt chronological data splits, reserving future interactions for validation and testing to prevent temporal information leakage.

\begin{table}[t]
\centering
\scriptsize
\setlength{\tabcolsep}{4pt}
\renewcommand{\arraystretch}{1.05}
\caption{
Statistics of the five recommendation datasets.
}
\label{tab:dataset_statistics}
\begin{tabular}{lrrrr}
\toprule
Dataset & Users & Items & Interactions & Density \\
\midrule
Software & 25,366 & 12,806 & 404,826 & 0.125\% \\
Industrial & 5,615 & 17,630 & 79,442 & 0.080\% \\
DoubanBook & 1,777 & 70,205 & 155,525 & 0.125\% \\
KuaiRec & 7,171 & 10,611 & 846,408 & 1.112\% \\
MicroLens & 50,000 & 19,220 & 359,708 & 0.037\% \\
\bottomrule
\end{tabular}
\end{table}

\paragraph{Recommendation Pathways and Baselines.}
Agent-R integrates five recommendation pathways: NCL and DiffRec for collaborative recommendation, Qwen3-Embedding-4B for semantic retrieval, Mem-Ret for history-based retrieval, and a popularity-based pathway.
Each pathway produces ranked candidates, with the reference collaborative pathway selected according to validation Recall@50.

We compare Agent-R against specialized recommendation models and multi-path fusion baselines, including RRF, CombMNZ, validation-weighted fusion, and LambdaMART.
These fusion methods operate on the same underlying recommendation pathways.
We additionally include LLMRank, a zero-shot LLM-based ranking baseline that uses Qwen2.5-7B-Instruct to rerank the candidates from RRF while retaining the original order of the remaining candidates.

\paragraph{Agent-R Implementation.}
Agent-R uses Qwen2.5-7B-Instruct for the Memory Agent, Planning Agent, and Ranking Agent.
The Memory Agent constructs short-term and long-term preference representations from user interaction histories and available item attributes.
The frozen Planning Agent generates user-conditioned evidence coordination policies from aggregate retrieval diagnostics, which are applied by a deterministic Candidate Executor.

The Candidate Executor constructs a slate of $K=50$ items using the reference pathway and complementary candidates.
The reference retention depth $h$ and complementary admission budget $b$ are treated as hyperparameters selected using validation performance.
The Ranking Agent subsequently scores the adapted candidates using contextual user preferences, item information, and candidate-stage evidence.
Final rankings combine learned contextual scores with a rank-based candidate prior, as described in Section~\ref{sec:contextual_preference_refinement}.

\paragraph{Training Configuration.}
The Ranking Agent is fine-tuned using LoRA with rank $r=16$, scaling factor $\alpha_{\mathrm{LoRA}}=32$, and dropout $0.05$.
The scalar prediction head is trained jointly with the LoRA parameters.
We use the listwise ranking objective with contextual score regularization described in Appendix~\ref{sec:appendix_ranking_optimization}.

Optimization uses AdamW with learning rates of $1\times10^{-4}$ for LoRA parameters and $1\times10^{-3}$ for the prediction head, together with gradient clipping at $1.0$.
Training employs bf16 precision, FlashAttention-2, and gradient checkpointing, with an effective batch size of 64 users across eight GPUs using gradient accumulation.
The training-time fusion coefficient is fixed, while the inference-time coefficient and ranking prior are selected on the development set.

\paragraph{Evaluation Protocol.}
We report Recall@10, Recall@50, NDCG@10, and NDCG@50.
Agent-R ranks a candidate slate of $K=50$ items, with top-10 metrics computed from its first ten positions.
Model selection and configurable hyperparameters, including reference pathway selection, reference retention depth $h$, complementary admission budget $b$, ranking prior, and contextual fusion strength, are determined using validation data.
The Planning Agent remains frozen and generates user-specific coordination decisions from available retrieval diagnostics.

All reported recommendation results are evaluated on the complete TEST population.
Statistical significance is assessed through paired bootstrap resampling over users with 10,000 resamples.

\paragraph{Prompt Templates.}
The prompt templates used by the Memory Agent, Planning Agent, and Ranking Agent are provided in Appendix~\ref{app:agent_prompts}.

\subsection{Complementary Coverage of Heterogeneous Recommendation Pathways}

Table~\ref{tab:route_union} provides a complementary analysis of the candidate opportunities exposed by heterogeneous recommendation pathways.
Compared with the selected base recommender, the union of route-specific top-50 lists substantially increases relevant-item coverage across all four datasets, with relative gains ranging from 47.8\% to 98.1\%.
The improvements are particularly pronounced on Industrial and MicroLens, where the union nearly doubles the coverage of the base route.
These results highlight the potential value of recommendation evidence that remains inaccessible through a single pathway.
Importantly, the union is not constrained to a 50-item slate and therefore represents an expanded candidate pool rather than a budget-matched recommendation strategy.
The challenge is to translate this complementary coverage into effective candidate consideration under a fixed budget, motivating Agent-R's evidence-guided candidate adaptation.

\begin{table}[t]
\centering
\scriptsize
\setlength{\tabcolsep}{2.5pt}
\renewcommand{\arraystretch}{0.95}
\caption{
Complementary candidate coverage from heterogeneous recommendation pathways.
Union coverage measures the fraction of relevant items retrieved by at least one route within its top-50 list.
Unlike the base route, the union is not restricted to 50 candidates and represents potential coverage rather than budget-matched recommendation performance.
}
\label{tab:route_union}
\begin{tabular}{@{}lcccc@{}}
\toprule
Dataset & Base Route & Base R@50 & Union Coverage & Gain \\
\midrule
Software    & DiffRec & 0.2980 & 0.4406 & $+47.8\%$ \\
Industrial  & NCL     & 0.0800 & 0.1584 & $+98.1\%$ \\
KuaiRec     & DiffRec & 0.1203 & 0.1910 & $+58.7\%$ \\
MicroLens   & NCL     & 0.0726 & 0.1418 & $+95.3\%$ \\
\bottomrule
\end{tabular}
\end{table}

\subsection{Contextual Preference Refinement and Ranking Priors}

Table~\ref{tab:agency_allocation} provides detailed comparisons of contextual preference refinement and its integration with candidate-stage ranking priors.
Agent-R outperforms Direct LLM Fusion across all four datasets, indicating that directly combining heterogeneous recommendation evidence through an LLM does not necessarily yield effective personalized recommendations.
However, Direct LLM Fusion also exhibits lower candidate coverage, so these differences should not be attributed solely to ranking quality.
Among the variants sharing the same adapted candidate slate, Agent-R achieves the strongest NDCG@10 on Software and Industrial, improving upon both prior-only and contextual-only ranking.
In contrast, contextual-only ranking performs better on KuaiRec and MicroLens, suggesting that incorporating the inherited ranking prior is not uniformly beneficial across domains.

Notably, Recall@50 remains identical among the three fixed-slate variants, confirming that their performance differences arise from candidate prioritization rather than candidate availability.
The results further highlight the importance of contextual preference information, particularly on KuaiRec, where contextual-only ranking achieves an NDCG@10 of 0.0653 compared with 0.0155 for prior-only ranking.
These findings suggest that contextual preference refinement provides valuable ranking signals, while its effective integration with candidate-stage priors remains domain-dependent.

\begin{table}[t]
\centering
\scriptsize
\setlength{\tabcolsep}{4pt}
\renewcommand{\arraystretch}{1.08}

\caption{
Comparison of contextual preference refinement strategies.
Prior Only uses the candidate-stage ranking prior, Contextual Only uses the learned contextual scores without prior fusion, and Agent-R combines both.
These three variants share the same adapted candidate slate, while Direct LLM Fusion is a separate recommendation baseline with potentially different candidate coverage.
}
\label{tab:agency_allocation}

\begin{tabular}{llcccc}
\toprule
Dataset & Method & N@10 & R@10 & N@50 & R@50 \\
\midrule

\multirow{4}{*}{Software}
& Prior Only
& 0.0790 & 0.1404 & 0.1198 & 0.3185 \\
& Contextual Only
& 0.0812 & 0.1393 & 0.1221 & 0.3185 \\
& Direct LLM Fusion
& 0.0433 & 0.0810 & 0.0757 & 0.2187 \\
& Agent-R
& \textbf{0.0851} & \textbf{0.1510} & \textbf{0.1240} & 0.3185 \\
\midrule

\multirow{4}{*}{Industrial}
& Prior Only
& 0.0220 & 0.0399 & 0.0344 & 0.0950 \\
& Contextual Only
& 0.0164 & 0.0290 & 0.0309 & 0.0950 \\
& Direct LLM Fusion
& 0.0156 & 0.0265 & 0.0258 & 0.0698 \\
& Agent-R
& \textbf{0.0229} & \textbf{0.0420} & \textbf{0.0348} & 0.0950 \\
\midrule

\multirow{4}{*}{KuaiRec}
& Prior Only
& 0.0155 & 0.0379 & 0.0360 & 0.1308 \\
& Contextual Only
& \textbf{0.0653} & \textbf{0.0962} & \textbf{0.0730} & 0.1308 \\
& Direct LLM Fusion
& 0.0060 & 0.0141 & 0.0166 & 0.0643 \\
& Agent-R
& 0.0615 & 0.0941 & 0.0695 & 0.1308 \\
\midrule

\multirow{4}{*}{MicroLens}
& Prior Only
& 0.0142 & 0.0304 & 0.0279 & 0.0934 \\
& Contextual Only
& \textbf{0.0214} & \textbf{0.0436} & \textbf{0.0324} & 0.0934 \\
& Direct LLM Fusion
& 0.0127 & 0.0268 & 0.0197 & 0.0572 \\
& Agent-R
& 0.0199 & 0.0413 & 0.0314 & 0.0934 \\

\bottomrule
\end{tabular}
\end{table}

\subsection{How Does User Memory Support Contextual Preference Refinement?}

\begin{figure}[t]
    \centering
    \includegraphics[width=0.8\columnwidth]{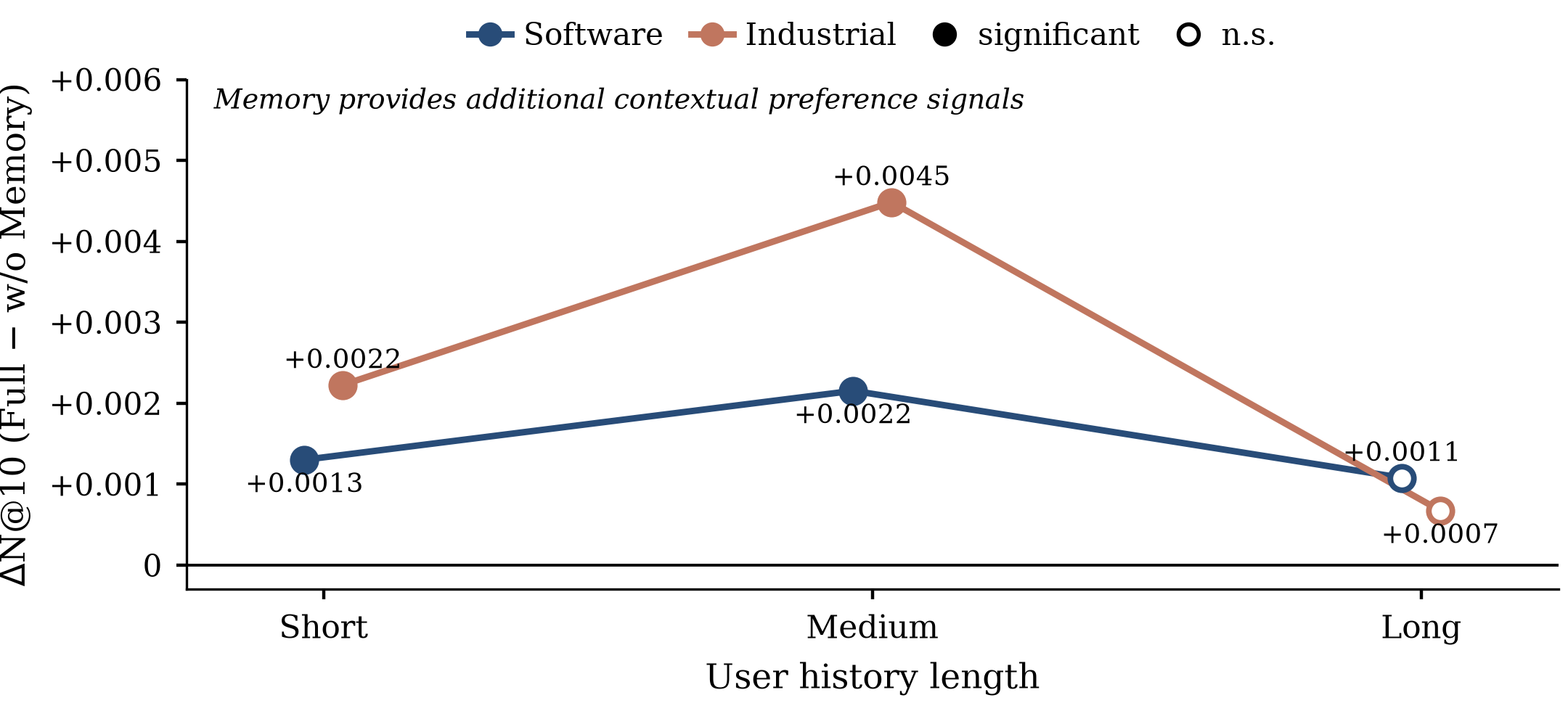}
    \caption{
    Contribution of user memory across different history-length regimes.
    The gain is measured as the NDCG@10 difference between the full Agent-R ranker and its counterpart using only a deterministic user profile.
    Memory yields positive gains across all groups, with the largest improvements appearing for medium-history users on both representative datasets.
    Filled markers indicate statistically significant gains, while hollow markers indicate non-significant ones.
    }
    \label{fig:memory_history}
\end{figure}

Figure~\ref{fig:memory_history} examines the contribution of LLM-based short-term and long-term memory within the ranking stage.
We measure the gain of memory as the NDCG@10 difference between the full Agent-R ranker and its counterpart using only the deterministic user profile.
The analysis is reported on Software and Industrial as two representative domains.

A consistent pattern emerges across both datasets: memory provides positive ranking gains for users with short, medium, and long interaction histories, but its benefit is strongest for \emph{medium-history} users.
On Software, memory improves NDCG@10 by $+0.0013$, $+0.0022$, and $+0.0011$ for short-, medium-, and long-history groups, respectively, with significant gains for the short and medium groups.
On Industrial, the corresponding gains are $+0.0022$, $+0.0045$, and $+0.0007$, again with the clearest improvements appearing in the short and medium regimes.
These results suggest that memory is most useful when user history is informative but not yet sufficient to fully determine fine-grained preferences from deterministic statistics alone.

\subsection{Do Contextual Preference Scores Identify Relevant Candidates?}

\begin{figure}[t]
    \centering
    \includegraphics[width=\columnwidth]{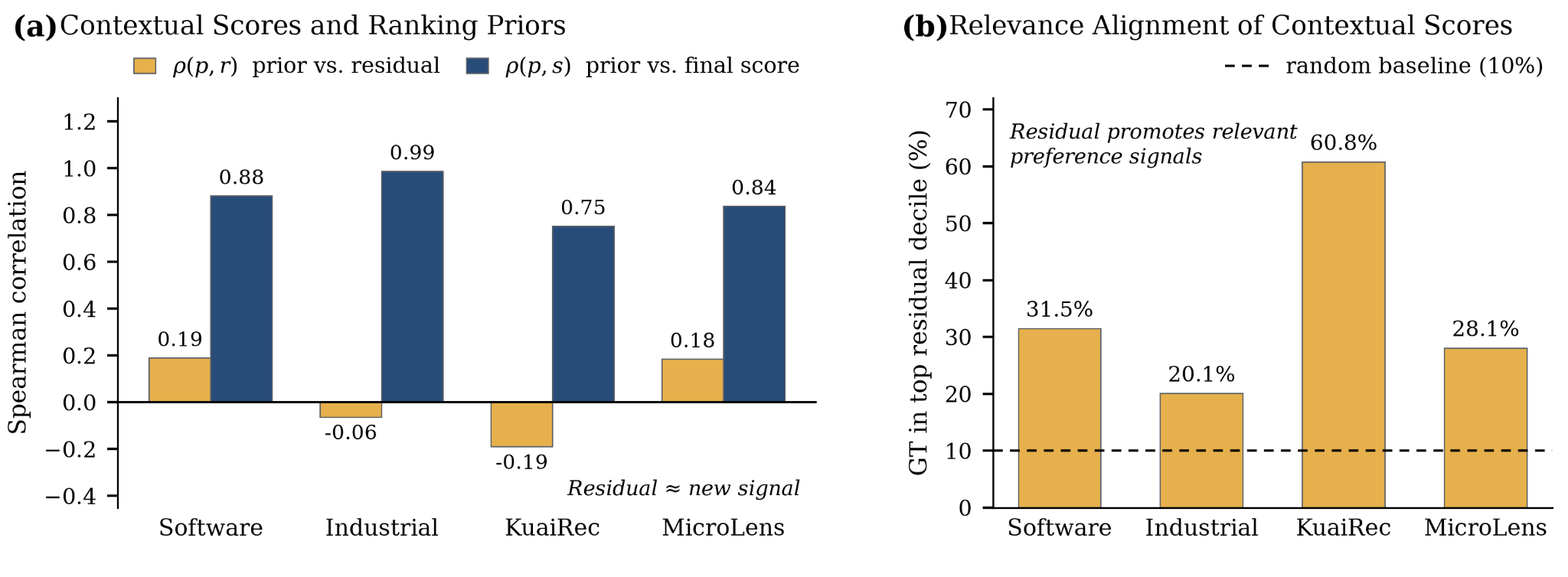}
    \caption{
    Analysis of learned contextual preference scores.
    (a) Spearman correlations between contextual scores, candidate-stage ranking priors, and final combined scores.
    (b) Percentage of ground-truth relevant items appearing in the highest contextual-score decile, compared with the 10\% random-ranking baseline.
    }
    \label{fig:residual_behavior}
\end{figure}

Figure~\ref{fig:residual_behavior} further examines whether the Ranking Agent learns meaningful preference signals beyond the candidate-stage ranking prior.
As shown in Figure~\ref{fig:residual_behavior}(a), contextual scores exhibit weak correlations with the inherited prior ($\rho(p,r)\in[-0.19,0.19]$), suggesting that they capture ranking information distinct from the original ordering.
Meanwhile, the final combined scores remain strongly correlated with the prior, reflecting the influence of existing recommendation evidence on personalized ranking decisions.

More importantly, Figure~\ref{fig:residual_behavior}(b) evaluates whether these contextual scores are aligned with actual item relevance.
Across all four datasets, ground-truth items are substantially more likely to appear in the highest-scoring contextual decile than under random ranking (10\%).
The enrichment is particularly pronounced on KuaiRec, where 60.8\% of relevant targets fall within the top decile, followed by Software (31.5\%) and MicroLens (28.1\%).
These findings provide direct evidence that the Ranking Agent learns relevance-aligned contextual preferences rather than merely producing scores different from the initial ranking.
Together with the prior-comparison results, they highlight how contextual preference refinement introduces additional ranking information that can be incorporated into personalized decisions.

\subsection{How Do Individual Recommendation Pathways Affect Candidate Coverage?}

\begin{figure}[t]
    \centering
    \includegraphics[width=\columnwidth]{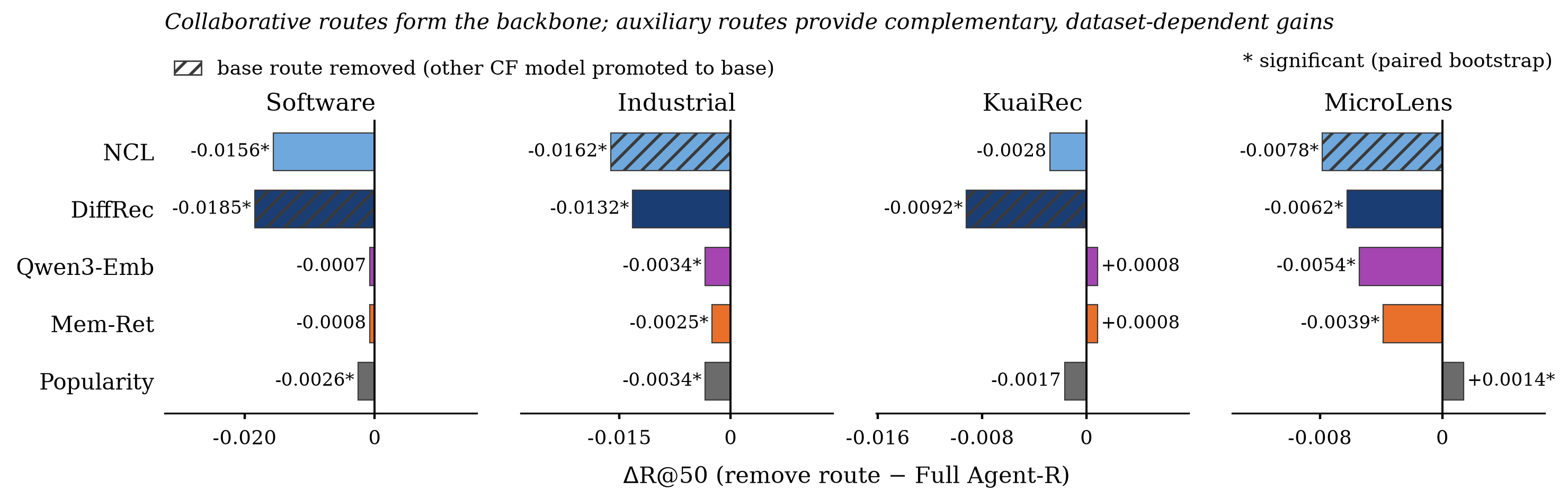}
    \caption{
    Leave-one-route-out analysis of candidate coverage.
    Changes in Recall@50 reveal the contributions of collaborative, semantic, memory-based, and popularity pathways across domains.
    Hatched bars indicate removal of the reference pathway, for which the remaining collaborative model becomes the reference.
    $^{*}$ denotes a statistically significant change under paired bootstrap evaluation.
    }
    \label{fig:route_robustness}
\end{figure}

Figure~\ref{fig:route_robustness} examines the contribution of individual recommendation pathways through leave-one-route-out evaluation.
Removing collaborative pathways generally produces the largest reductions in Recall@50, highlighting their importance in establishing effective candidate coverage.
For instance, removing DiffRec decreases Recall@50 by 0.0185 on Software and 0.0092 on KuaiRec, while removing NCL results in a 0.0162 decline on Industrial.
When the reference pathway is removed, the remaining collaborative model is promoted to the reference position, making these results indicative of overall route-composition sensitivity rather than isolated source contributions.
Nevertheless, the consistent degradation demonstrates the importance of strong collaborative evidence in multi-path candidate consideration.

Auxiliary pathways provide additional but dataset-dependent benefits.
On MicroLens, removing semantic and memory-based retrieval reduces Recall@50 by 0.0054 and 0.0039, respectively, while all three auxiliary pathways contribute significantly on Industrial.
Conversely, removing Popularity improves Recall@50 on MicroLens by 0.0014, and removing semantic or memory retrieval yields small, non-significant improvements on KuaiRec.
These findings reveal that \textbf{additional recommendation evidence is not uniformly beneficial}: its contribution depends on both the domain and the existing pathway composition.
This further motivates evidence coordination that accounts for differences in pathway utility rather than treating all retrieval sources as equally informative.

\subsection{How Do Ranking Priors and Fine-Tuning Affect Personalized Recommendations?}
\label{sec:w2_controlled_analysis}

We further examine how candidate-stage ranking priors influence contextual preference refinement and whether Agent-R's improvements can be reproduced by independently fine-tuning an LLM ranker. We additionally report statistical significance to distinguish consistent ranking improvements from dataset-dependent effects.

\textbf{Sensitivity to Ranking Priors and Fusion Strength.}

\begin{figure}[t]
    \centering
    \includegraphics[width=\linewidth]{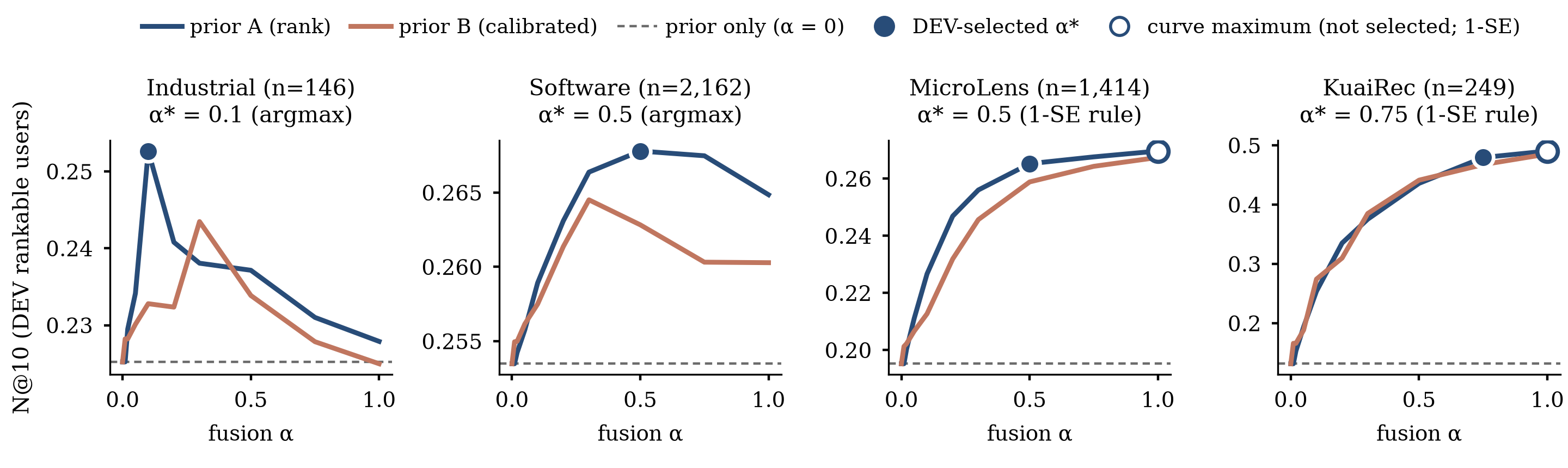}
    \caption{
    Sensitivity of contextual preference refinement to the fusion coefficient $\alpha$ under two candidate-stage ranking priors: a normalized rank prior (A) and a calibrated rank prior (B).
    NDCG@10 is evaluated on the rankable development subset.
    Filled markers indicate the selected configurations, while hollow markers indicate curve maxima.
    KuaiRec and MicroLens use the one-standard-error selection rule when the development optimum occurs at the search boundary.
    }
    \label{fig:w2_alpha_sensitivity}
\end{figure}

Figure~\ref{fig:w2_alpha_sensitivity} examines how contextual preference scores interact with different candidate-stage ranking priors.
We compare a normalized rank prior, $\phi_A(r)=-(r-1)/49$, with an isotonic-calibrated rank prior.
Although all four datasets select prior A, the preferred fusion coefficients vary considerably.
Industrial favors a relatively small coefficient ($\alpha=0.1$), whereas Software and MicroLens select $\alpha=0.5$, and KuaiRec selects $\alpha=0.75$.
Notably, increasing the contextual contribution beyond the selected value does not consistently improve ranking quality, particularly on Industrial and Software.
These observations suggest that \textbf{the effective balance between candidate-stage evidence and contextual preferences varies across recommendation domains}, motivating development-based selection rather than a uniform fusion strategy.

\textbf{Comparison with an Independently Fine-Tuned LLM Ranker.}

\begin{table}[t]
\centering
\scriptsize
\setlength{\tabcolsep}{4pt}
\renewcommand{\arraystretch}{1.12}
\caption{
Comparison with an independently fine-tuned LLM ranker.
Both methods use the same Qwen2.5-7B backbone, LoRA configuration, and listwise training protocol.
The Pure Ranker uses the original collaborative candidate slate and raw user--item information, without Agent-R's multi-path adaptation, structured memory, or ranking prior.
NDCG@10 differences include paired-bootstrap 95\% confidence intervals.
All results use the full test population.
}
\label{tab:w2_matched_finetuning}
\begin{tabular}{lccccc}
\toprule
\multirow{2}{*}{Dataset}
& \multicolumn{2}{c}{N@10}
& \multicolumn{2}{c}{$\Delta$ N@10}
& \multirow{2}{*}{$\Delta$ R@50} \\
\cmidrule(lr){2-3}\cmidrule(lr){4-5}
& Pure Ranker & Agent-R & $\Delta$ & 95\% CI & \\
\midrule
Software
& 0.0797 & \textbf{0.0851}
& $+0.0054$ & $[+0.0034, +0.0075]$
& $+0.0204$ \\
Industrial
& 0.0119 & \textbf{0.0229}
& $+0.0111$ & $[+0.0080, +0.0142]$
& $+0.0151$ \\
KuaiRec
& 0.0567 & \textbf{0.0615}
& $+0.0048$ & $[+0.0020, +0.0076]$
& $+0.0105$ \\
MicroLens
& 0.0177 & \textbf{0.0199}
& $+0.0022$ & $[+0.0013, +0.0032]$
& $+0.0208$ \\
\bottomrule
\end{tabular}
\end{table}

To examine whether Agent-R's improvements can be reproduced through LLM fine-tuning alone, we compare it with an independently trained \emph{Pure Ranker}.
Both methods use the same language model backbone, parameter-efficient fine-tuning configuration, and listwise recommendation objective.
However, the Pure Ranker operates on the original collaborative candidate slate using raw interaction history and item information, without the additional recommendation evidence and contextual representations provided by Agent-R.

As shown in Table~\ref{tab:w2_matched_finetuning}, Agent-R achieves statistically significant NDCG@10 improvements across all four datasets, with gains ranging from $+0.0022$ to $+0.0111$.
These improvements are accompanied by higher candidate coverage, indicating that the complete framework benefits from both multi-path candidate consideration and contextual preference refinement.
Importantly, this comparison evaluates the overall system rather than isolating the contribution of individual components, since the two rankers operate on different candidate slates and input representations.
Nevertheless, the results demonstrate that independently fine-tuning an LLM ranker on the original candidate slate does not reproduce Agent-R's recommendation performance.

\textbf{Statistical Significance of Contextual Ranking.}

\begin{table}[t]
\centering
\scriptsize
\setlength{\tabcolsep}{5pt}
\renewcommand{\arraystretch}{1.12}
\caption{
Paired-bootstrap analysis of contextual preference refinement.
Values report NDCG@10 differences between Agent-R and prior-only or contextual-only ranking on the same adapted candidate slate.
Confidence intervals are computed from 10,000 user-level bootstrap resamples.
}
\label{tab:w2_bootstrap}
\begin{tabular}{lcccc}
\toprule
\multirow{2}{*}{Dataset}
& \multicolumn{2}{c}{vs. Prior Only}
& \multicolumn{2}{c}{vs. Contextual Only} \\
\cmidrule(lr){2-3}\cmidrule(lr){4-5}
& $\Delta$ & 95\% CI & $\Delta$ & 95\% CI \\
\midrule
Software
& $+0.0061$ & $[+0.0052, +0.0071]$
& $+0.0039$ & $[+0.0027, +0.0050]$ \\
Industrial
& $+0.0009$ & $[-0.0003, +0.0021]$
& $+0.0065$ & $[+0.0040, +0.0091]$ \\
KuaiRec
& $+0.0460$ & $[+0.0421, +0.0501]$
& $-0.0038$ & $[-0.0056, -0.0020]$ \\
MicroLens
& $+0.0057$ & $[+0.0051, +0.0063]$
& $-0.0016$ & $[-0.0022, -0.0009]$ \\
\bottomrule
\end{tabular}
\end{table}

Table~\ref{tab:w2_bootstrap} reports paired-bootstrap comparisons of different ranking configurations under identical adapted candidate slates.
Agent-R significantly outperforms prior-only ranking on Software, KuaiRec, and MicroLens, confirming that contextual preference modeling contributes additional ranking utility.
On Industrial, the improvement over the prior alone is not statistically significant.
Comparisons with contextual-only ranking further reveal that prior fusion is beneficial on Software and Industrial but significantly reduces performance on KuaiRec and MicroLens.
Together, these findings reinforce an important distinction: \textbf{contextual preference information provides useful ranking signals, but incorporating existing ranking priors is not universally beneficial}.
The effectiveness of their combination depends on the recommendation domain and the quality of the candidate-stage ordering.

\subsection{Does LLM-Based Planning Improve Candidate Coverage?}
\label{sec:planner_isolation}

To isolate the contribution of the Planning Agent, we compare LLM-guided evidence coordination with deterministic candidate adaptation under identical retrieval routes, calibrated evidence, candidate pools, and 50-item budgets.
Four configurations are considered: \emph{Base Only}, which uses the original collaborative candidates; \emph{Static Uniform}, which applies neutral evidence adjustments; \emph{Static DEV-Tuned}, which uses a global evidence-adjustment policy selected on validation data; and \emph{LLM Planner}, which produces user-conditioned adjustments from retrieval diagnostics.

\begin{table*}[t]
\centering
\scriptsize
\setlength{\tabcolsep}{3.5pt}
\renewcommand{\arraystretch}{1.15}
\caption{
Budget-matched comparison of LLM-guided and deterministic candidate adaptation.
All expansion variants share the same retrieval infrastructure, evidence calibration, candidate pools, and 50-item output budget.
Recall@50 is evaluated on the full test population.
Differences are computed as LLM Planner minus the corresponding static policy, with 95\% confidence intervals from 10,000 paired-bootstrap resamples.
}
\label{tab:q4_planner_isolation}
\begin{tabular}{lcccccccc}
\toprule
\multirow{2}{*}{Dataset}
& \multicolumn{4}{c}{Recall@50}
& \multicolumn{2}{c}{LLM Planner $-$ Uniform}
& \multicolumn{2}{c}{LLM Planner $-$ DEV-Tuned} \\
\cmidrule(lr){2-5}
\cmidrule(lr){6-7}
\cmidrule(lr){8-9}
& Base Only & Uniform & DEV-Tuned & LLM Planner
& $\Delta$ & 95\% CI
& $\Delta$ & 95\% CI \\
\midrule
Software
& 0.2980 & 0.3163 & \textbf{0.3191} & 0.3185
& $+0.0022$ & $[+0.0005, +0.0039]$
& $-0.0007$ & $[-0.0016, +0.0002]$ \\
Industrial
& 0.0800 & 0.0947 & 0.0946 & \textbf{0.0950}
& $+0.0004$ & $[-0.0018, +0.0025]$
& $+0.0004$ & $[-0.0017, +0.0025]$ \\
KuaiRec
& 0.1203 & \textbf{0.1322} & 0.1315 & 0.1308
& $-0.0014$ & $[-0.0033, +0.0006]$
& $-0.0007$ & $[-0.0022, +0.0007]$ \\
MicroLens
& 0.0726 & 0.0932 & \textbf{0.0937} & 0.0934
& $+0.0002$ & $[-0.0006, +0.0010]$
& $-0.0003$ & $[-0.0011, +0.0005]$ \\
\bottomrule
\end{tabular}
\end{table*}

Table~\ref{tab:q4_planner_isolation} shows that multi-route candidate adaptation consistently improves Recall@50 over the original collaborative backbone.
However, the incremental contribution of LLM-based planning is more limited.
Compared with uniform evidence coordination, the LLM Planner achieves a statistically significant improvement on Software ($+0.0022$), while differences on the remaining datasets are not significant.
Moreover, its performance is statistically comparable to the DEV-tuned static policy across all four datasets.

These findings distinguish the effectiveness of \textbf{evidence-guided candidate adaptation} from the additional value of \textbf{LLM-generated coordination policies}.
The primary coverage gains arise from integrating calibrated evidence across complementary recommendation pathways, while the Planning Agent provides user-conditioned evidence adjustments without consistently outperforming simpler static alternatives.
This suggests that effective candidate consideration does not inherently depend on LLM-based policy generation, highlighting both the value of heterogeneous evidence coordination and the limitations of the current planning mechanism.

\subsection{Can Selective Contextual Ranking Reduce Inference Cost?}
\label{sec:selective_intervention}

While contextual preference refinement improves recommendation quality, applying the Ranking Agent to every user introduces additional inference overhead.
We investigate whether lightweight recommendation signals can identify users who benefit most from contextual ranking, allowing selective refinement under a limited inference budget.
Specifically, we conduct a post-hoc gating analysis using frozen Agent-R checkpoints and candidate slates.
A deterministic gate selects between contextual ranking and the candidate-stage prior based on pre-inference features, including interaction history length, cross-path agreement, and candidate evidence support.
Gating policies are selected exclusively on DEV and evaluated on the full TEST population, with random intervention at the same budget averaged over 20 seeds.

\begin{table}[t]
\centering
\scriptsize
\setlength{\tabcolsep}{4pt}
\renewcommand{\arraystretch}{1.12}
\caption{
Selective contextual ranking under approximately 50\% of the Ranking Agent inference budget.
NDCG@10 is evaluated on the full test population.
Gain Retained measures the proportion of Full Agent-R's improvement over Prior Only preserved by selective ranking.
Selective gating significantly outperforms random selection at the same budget under paired-bootstrap evaluation.
}
\label{tab:selective_intervention}
\begin{tabular}{lccccc}
\toprule
\multirow{2}{*}{Dataset}
& \multirow{2}{*}{Prior Only}
& \multirow{2}{*}{Full Agent-R}
& \multicolumn{2}{c}{50\% Budget}
& \multirow{2}{*}{Gain Retained} \\
\cmidrule(lr){4-5}
& & & Random & Selective & \\
\midrule
KuaiRec
& 0.0155 & 0.0615 & 0.0391
& \textbf{0.0530} & 82\% \\
MicroLens
& 0.0142 & 0.0199 & 0.0170
& \textbf{0.0194} & 91\% \\
\bottomrule
\end{tabular}
\end{table}

As shown in Table~\ref{tab:selective_intervention}, selective ranking retains 82\% and 91\% of Agent-R's NDCG@10 improvements on KuaiRec and MicroLens, respectively, while requiring approximately half of the Ranking Agent forward passes.
Both results significantly outperform random intervention under the same budget.
On KuaiRec, a separate DEV-selected operating point further retains 97\% of the ranking gain while reducing Ranking Agent computation by 23.7\%.
Interestingly, stronger cross-path agreement is positively associated with the benefit of contextual ranking on these datasets, suggesting that refinement can remain valuable even when candidates receive substantial support from existing recommendation pathways.

These findings suggest that \textbf{contextual preference refinement need not be applied uniformly to every user} to retain much of its recommendation benefit.
However, the effectiveness of selective ranking is domain-dependent, with no comparable advantage over random gating observed on Software and Industrial.
Moreover, this analysis simulates selective inference using cached model outputs rather than measuring end-to-end serving latency.
It therefore provides evidence of a potential computation--quality trade-off, rather than establishing a deployed inference optimization.

\subsection{Inference Cost and Accuracy--Efficiency Trade-off}
\label{sec:inference_efficiency}

\paragraph{Computational Cost Breakdown.}
We first examine the computational characteristics of Agent-R's inference pipeline.
The primary online GPU cost comes from contextual scoring over a fixed 50-item candidate slate, involving approximately 9k--11k input tokens per user.
In contrast, the Memory and Planning Agents perform user-level inference that can be computed offline and cached, while candidate adaptation relies on deterministic CPU-based execution.
As reported in Table~\ref{tab:agentr_inference_efficiency}, the original ranking configuration requires 0.195--0.214 GPU-seconds per user across the four datasets.

Table~\ref{tab:inference_operations} further compares the inference operations of Agent-R with classical fusion and Direct LLM Fusion.
Direct LLM Fusion requires approximately 41--46 generative LLM calls per user, each producing a one-token score.
Agent-R instead performs one memory construction and one planning operation per user, both cacheable, followed by 50 non-generative candidate-level scoring evaluations that can be processed in batches.
Although generative calls and non-generative scoring operations are not computationally equivalent, this comparison illustrates how Agent-R separates reusable user-level computation from online contextual ranking.

\begin{table}[t]
\centering
\scriptsize
\setlength{\tabcolsep}{5pt}
\renewcommand{\arraystretch}{1.15}
\caption{
\textbf{Inference operation comparison per user.}
Offline LLM calls are cacheable, while online LLM score evaluations are non-generative and batchable.
Generative calls and non-generative scoring operations are not equivalent computational units.
}
\label{tab:inference_operations}
\begin{tabular}{lccc}
\toprule
\multirow{2}{*}{Method}
& Offline LLM & Online Generative & Online LLM \\
& Calls & Calls & Score Evaluations \\
\midrule
Classical Fusion  & 0 & 0      & 0  \\
Direct LLM Fusion & 0 & 41--46 & 0  \\
Agent-R           & 2 & 0      & 50 \\
\bottomrule
\end{tabular}
\end{table}

\paragraph{Optimized Inference Performance.}
To evaluate practical inference efficiency, we compare Agent-R with classical fusion and learning-to-rank methods on the same computing infrastructure.
Classical baselines run on a single CPU core, while Agent-R uses one datacenter GPU for contextual ranking.
We report warm inference latency (p50/p95), steady-state throughput, and GPU computation per 1,000 requests.
For Agent-R, latency combines separately profiled CPU candidate execution and GPU ranking stages, excluding model loading, network transmission, and request queuing.

\begin{table*}[t]
\centering
\scriptsize
\setlength{\tabcolsep}{5pt}
\renewcommand{\arraystretch}{1.12}
\caption{
\textbf{Inference efficiency and recommendation quality across four datasets.}
Classical methods run on one CPU core, while Agent-R uses one datacenter GPU.
Latency reports warm per-request p50/p95 in milliseconds; Agent-R values combine separately profiled execution and ranking stages rather than measured end-to-end serving latency.
Throughput is reported per CPU core or GPU, respectively, and GPU-s/1K denotes GPU-seconds per 1,000 requests.
Serving optimizations preserve the original Agent-R recommendation metrics.
}
\label{tab:agentr_inference_efficiency}
\resizebox{\textwidth}{!}{
\begin{tabular}{lllcccc}
\toprule
Dataset
& Method
& Hardware
& NDCG@10
& p50 / p95 (ms)
& Throughput (req/s)
& GPU-s / 1K \\
\midrule
\multirow{3}{*}{Software}
& LambdaMART
& CPU (1 core)
& 0.0782
& 4.6 / 5.0
& 217
& 0 \\
& Agent-R (Original)
& GPU (1 device)
& \multirow{2}{*}{\textbf{0.0851}}
& 196 / 214
& 5.1
& 195 \\
& Agent-R (Optimized)
& GPU (1 device)
&
& \textbf{83 / 94}
& \textbf{14.2}
& \textbf{70} \\
\midrule
\multirow{3}{*}{Industrial}
& RRF
& CPU (1 core)
& 0.0215
& 0.5 / 0.5
& 1957
& 0 \\
& Agent-R (Original)
& GPU (1 device)
& \multirow{2}{*}{\textbf{0.0229}}
& 216 / 220
& 4.7
& 214 \\
& Agent-R (Optimized)
& GPU (1 device)
&
& \textbf{95 / 110}
& \textbf{12.3}
& \textbf{82} \\
\midrule
\multirow{3}{*}{KuaiRec}
& LambdaMART
& CPU (1 core)
& 0.0500
& 4.6 / 4.9
& 217
& 0 \\
& Agent-R (Original)
& GPU (1 device)
& \multirow{2}{*}{\textbf{0.0615}}
& 212 / 217
& 4.8
& 207 \\
& Agent-R (Optimized)
& GPU (1 device)
&
& \textbf{65 / 73}
& \textbf{18.0}
& \textbf{56} \\
\midrule
\multirow{3}{*}{MicroLens}
& RRF
& CPU (1 core)
& 0.0143
& 0.7 / 0.7
& 1406
& 0 \\
& Agent-R (Original)
& GPU (1 device)
& \multirow{2}{*}{\textbf{0.0199}}
& 204 / 219
& 5.0
& 201 \\
& Agent-R (Optimized)
& GPU (1 device)
&
& \textbf{92 / 105}
& \textbf{12.5}
& \textbf{80} \\
\bottomrule
\end{tabular}
}
\end{table*}

As shown in Table~\ref{tab:agentr_inference_efficiency}, the original Agent-R implementation incurs substantially higher inference costs than classical recommendation methods.
To reduce this overhead, we employ padding-free sequence packing, shared prefix KV caching, cached user-context tokenization, and CPU--GPU pipelining to eliminate redundant computation across candidate-level scoring operations.
These optimizations achieve \textbf{2.2--3.3$\times$ lower p50 latency} and approximately \textbf{2.5--3.8$\times$ higher throughput} compared with the original implementation.
The optimized p50 latency ranges from 65 to 95 ms, with p95 at most 110 ms and GPU computation of 56--82 GPU-seconds per 1,000 requests.
Evaluation on the complete TEST population confirms identical Recall@10/50 and NDCG@10/50, with residual-score differences below $6.1\times10^{-7}$.

\paragraph{Recommendation Quality versus Inference Cost.}
Although classical recommendation methods remain substantially cheaper, Agent-R achieves higher recommendation quality by combining candidate adaptation with contextual preference refinement.
Compared with the strongest corresponding classical fusion baselines, Agent-R achieves relative NDCG@10 improvements of \textbf{8.8\% on Software, 23.0\% on KuaiRec, and 39.2\% on MicroLens}.
The improvement is more modest on Industrial (6.5\%), indicating that the benefits of additional contextual computation vary across domains.
Moreover, selective contextual ranking (Appendix~\ref{sec:selective_intervention}) offers a further trade-off, retaining 82--91\% of the full ranking improvements on KuaiRec and MicroLens under approximately half of the Ranking Agent invocation budget.
Together, these results show that Agent-R introduces additional inference costs relative to classical methods, but optimized execution and selective contextual ranking substantially improve its accuracy--efficiency trade-off.

\subsection{Representative Agent Prompts}
\label{app:agent_prompts}

We provide representative prompt templates for the three LLM-based modules in Agent-R: the Memory Module, Planning Agent, and Ranking Agent. The Memory Module constructs structured user preference states from historical interactions, the Planning Agent determines bounded evidence coordination policies over heterogeneous routes, and the Ranking Agent estimates contextual preference residuals over an existing recommendation prior. For readability, we provide cleaned and normalized prompt templates derived from the prompts used in our experiments. We omit implementation-only fields and runtime bookkeeping while retaining the core inputs, decision rules, and output structures that determine each module's behavior.

\begin{tcolorbox}[
    title={Memory Module Prompt},
    colback=gray!3,
    colframe=gray!60,
    fonttitle=\bfseries,
    breakable
]
\small\ttfamily

You are a user Memory Module for a recommender system.
You convert interaction evidence into compact short-term and long-term user
memory for personalized recommendation.
Use only the provided evidence and do not invent unsupported preferences. \\[4pt]

\textbf{RUNTIME INPUTS} \\[2pt]

USER HISTORY SUMMARY: \\
\quad <interaction statistics and history length> \\

RECENT INTERACTIONS: \\
\quad <recent items with title, brand, and category information> \\

USER STATISTICS: \\
\quad <frequent categories, brands, and representative items> \\[4pt]

\textbf{INSTRUCTIONS} \\[2pt]

Construct reusable preference memories from the observed evidence. \\

Identify:
\quad -- short-term interests and recent intents; \\
\quad -- stable long-term categories and brands; \\
\quad -- persistent preference patterns; \\
\quad -- representative historical items. \\

Keep each memory field concise and suitable for downstream recommendation.
Do not infer preferences that are not supported by the provided interactions. \\[4pt]

\textbf{OUTPUT} \\[2pt]

Return a JSON object containing:

\{
\quad "short\_term\_intents": [...], \\
\quad "long\_term\_categories": [...], \\
\quad "long\_term\_brands": [...], \\
\quad "stable\_preferences": [...], \\
\quad "representative\_items": [...] \\
\}

Output strict JSON only.
\end{tcolorbox}

\begin{tcolorbox}[
    title={Planning Agent Prompt},
    colback=gray!3,
    colframe=gray!60,
    fonttitle=\bfseries,
    breakable
]
\small\ttfamily

You are the Coordination Planner in a multi-route recommender system.
You do not select recommendation items.
Instead, you define a constrained intervention policy that a deterministic
executor applies over heterogeneous recommendation routes. \\[4pt]

\textbf{RUNTIME INPUTS} \\[2pt]

USER COORDINATION DIAGNOSTICS: \\
\quad <route reliability, validation statistics, cross-route support, and
user preference compatibility> \\

AVAILABLE ROUTES: \\
\quad <collaborative, semantic, memory, and popularity routes> \\[4pt]

\textbf{INSTRUCTIONS} \\[2pt]

Determine how much each evidence source should contribute for this user.

Consider:
\quad -- route reliability and validation strength; \\
\quad -- agreement among multiple routes; \\
\quad -- compatibility between retrieved evidence and user preference. \\

You are not responsible for final item selection.
Only output bounded evidence adjustments:

\quad down: reduce contribution; \\
\quad neutral: keep the default contribution; \\
\quad up: emphasize reliable complementary evidence. \\

Prefer conservative adjustments and avoid unnecessary intervention. \\[4pt]

\textbf{OUTPUT} \\[2pt]

Return a JSON policy:

\{
\quad "source\_trust": \{ \\
\qquad "semantic": "...", \\
\qquad "memory": "...", \\
\qquad "collaborative": "...", \\
\qquad "popularity": "..." \\
\quad \}, \\
\quad "evidence\_weights": \{... \} \\
\}

Output strict JSON only.
\end{tcolorbox}

\begin{tcolorbox}[
    title={Ranking Agent Prompt},
    colback=gray!3,
    colframe=gray!60,
    fonttitle=\bfseries,
    breakable
]
\small\ttfamily

You are a recommendation ranking expert judging one candidate for a user.
Your goal is to estimate candidate-level preference compatibility using user
context and recommendation evidence. \\[4pt]

\textbf{RUNTIME INPUTS} \\[2pt]

USER PROFILE: \\
\quad <structured short-term and long-term preference memory> \\

CANDIDATE ITEM: \\
\quad <title, brand, and description> \\

RECOMMENDATION EVIDENCE: \\
\quad <base rank, candidate provenance, and route-level evidence> \\[4pt]

\textbf{INSTRUCTIONS} \\[2pt]

Assess how likely this candidate matches the user's next interaction.

Use both user preference context and recommendation evidence.
Provide complementary preference information beyond the existing recommendation
prior rather than replacing the original recommendation structure. \\[4pt]

\textbf{OUTPUT} \\[2pt]

A contextual representation used to compute a bounded residual preference
signal for final ranking.
No text generation is required.
\end{tcolorbox}

\end{document}